\documentclass[a4paper,twocolumn,11pt,allowtoday]{quantumarticle}
\pdfoutput=1
\usepackage[utf8]{inputenc}
\usepackage[english]{babel}
\usepackage[T1]{fontenc}
\usepackage{amsmath}
\usepackage{amssymb}
\usepackage{graphicx}
\usepackage{enumitem}
\usepackage{dcolumn}
\usepackage{bm}
\usepackage[numbers,sort&compress]{natbib}
\usepackage{hyperref}
\usepackage{color}
\usepackage{braket}
\usepackage{amsthm}
\usepackage{mathtools}
\mathtoolsset{showonlyrefs}

\newtheorem{theorem}{Theorem}
\newtheorem{lemma}{Lemma}

\newtheorem{corollary}{Corollary}

\definecolor{darkgreen}{RGB}{0,100,0}

\begin{document}

\title{An $O(p^{-1})$ Scaling Law for Counterdiabatic-Inspired QAOA}

\author{Ayan Biswas}
 \email{ayanbiswas@iisc.ac.in}\author{Navin Kashyap}\email{nkashyap@iisc.ac.in}
  \thanks{the work of N.K.\ is supported in part by the ANRF MATRICS grant ANRF/ARGM/2025/000814/MTR.}\author{Aditya Gopalan}\email{aditya@iisc.ac.in}
\affiliation{Department of Electrical Communication Engineering, Indian Institute of Science, C V Raman Road, Bangalore-560012}

\date{\today}

\begin{abstract}
{}
Parameter training in the quantum approximate optimization algorithm (QAOA) becomes prohibitively expensive at large circuit depths, motivating the use of prescribed (zero-training) parameter schedules. For certain parameter schedules, we analyze how the residual energy decays with the circuit depth $p$. A baseline analysis of piecewise-constant schedules gives a residual-energy upper bound of $O(p^{-2/3})$. Our main contribution is the rigorous derivation of an improved $O(p^{-1})$ upper bound on the residual energy for counterdiabatic (CD)-inspired QAOA~\cite{wurtz_counterdiabaticity_2022}. In both cases, our analysis assumes that the target energy level of the time-varying Hamiltonian in QAOA stays separated from the rest of the spectrum by at least a fixed positive gap throughout the evolution. In simulations, we observe residual-energy decay consistent with $O(p^{-1})$ for the CD-inspired schedule up to depths $p > 10^7$ on canonical models, the asymmetric Ising model and MaxCut on regular graphs, and up to $p \approx 7\times10^6$ on syndrome decoding of linear codes. Given the same computational time budget, we empirically observe that the untrained CD-inspired schedule reaches lower errors than gradient-based and derivative-free optimization of all $2p$ angles. However, when the CD-inspired schedule is compared against other prescribed schedules, such as Trotterized Quantum Annealing, its advantage depends on the problem. In this work, we devote particular attention to the syndrome decoding application.
\end{abstract}
\maketitle

\section{Introduction}

The quantum approximate optimization algorithm (QAOA) has emerged as a leading candidate for leveraging near-term quantum devices to tackle combinatorial optimization problems~\cite{farhi_quantum_2014}. By alternating between a problem (cost) Hamiltonian $H_C$ and a mixing Hamiltonian $H_M$, QAOA generates a parameterized quantum state whose quality improves with circuit depth $p$. At depth $p$, the algorithm depends on $2p$ variational parameters $(\beta_j, \gamma_j)$, $j = 1, \dots, p$, which must in principle be jointly optimized to maximize the cost expectation value. This constitutes a high-dimensional, optimization problem whose optimal parameters are generally instance-dependent, and the optimization becomes prohibitively expensive for $p \gtrsim 100$~\cite{farhi_quantum_2014}. This fundamental scalability barrier motivates the design of \emph{prescribed} (zero-training) parameter schedules: closed-form rules that fix all $2p$ angles without instance-specific optimization.

Two natural families of prescriptive schedules arise from discretizing continuous-time adiabatic evolution. In the limit of large depth, QAOA is known to approximate continuous adiabatic evolution under the interpolating Hamiltonian $H(s) = (1-s)H_M + s H_C$, $s \in [0,1]$. Let $|\psi_p\rangle$ denote the output state of depth-$p$ QAOA, obtained by applying $p$ alternating layers $e^{-i\beta_jH_M}e^{-i\gamma_jH_C}$ to the initial state $|\psi_0\rangle$, the extremal eigenstate of $H_M$ (see Section~\ref{sec:qaoa_ansatz}). Binkowski et al.~\cite{binkowski_elementary_2024} gave the first formal proof that QAOA converges to the true optimum as $p \to \infty$, i.e.,
\begin{equation*}
\langle \psi_p | H_C | \psi_p \rangle \longrightarrow E_\text{opt} \quad \text{as } p \to \infty,
\end{equation*}
where $E_\text{opt}$ is the optimum (maximum/minimum) eigenvalue of $H_C$, and the angles follow a prescribed schedule obtained from a piecewise-constant discretization of the adiabatic evolution.  {}{} Binkowski et al.\, however, did not provide an explicit convergence rate. Under the additional uniform-gap assumptions of Section~\ref{sec:scaling}, we derive a baseline bound on the \emph{residual energy}, $\epsilon_{\mathrm{res}}(p) = O(p^{-2/3})$, where
\begin{equation}
  \epsilon_{\mathrm{res}}(p) =
  \begin{cases}
    \dfrac{E_{\max} - \langle \psi_p | H_C | \psi_p \rangle}{|E_{\max}|},
      & \text{maximization}, \\[2ex]
    \dfrac{\langle \psi_p | H_C | \psi_p \rangle - E_{\min}}{|E_{\min}|},
      & \text{minimization},
  \end{cases}
\end{equation}
and $E_{\max}$ and $E_{\min}$ are the largest and smallest eigenvalues of $H_C$ respectively. {}{}
This rate is derived under stronger assumptions than the general convergence result of Ref.~\cite{binkowski_elementary_2024}; we establish it
in Section~\ref{proof1a} for completeness and to serve as a baseline against which
we compare the $O(p^{-1})$ scaling obtained in this work. {}{}

\subsection*{An $O(p^{-1})$ Scaling Law}
Our main contribution is the derivation of an improved scaling law for a different family of prescribed schedules: counterdiabatic (CD)-inspired QAOA~\cite{wurtz_counterdiabaticity_2022}. Counterdiabatic driving provides a systematic framework for suppressing non-adiabatic transitions by augmenting the Hamiltonian with additional terms derived from the adiabatic gauge potential~\cite{claeys_floquet-engineering_2019}. Recent works have shown that such ideas can be adapted to QAOA by constructing time-discretized schedules that mimic counterdiabatic evolution, leading to improved empirical performance~\cite{wurtz_counterdiabaticity_2022}. We prove that for the parameter schedule prescribed by CD-inspired QAOA, the residual energy satisfies
{}{}
\[
\epsilon_{\mathrm{res}}(p) = O(p^{-1}),
\]
arising from a state error of $O(p^{-1/2})$, under the fixed-profile and uniform-gap assumptions of Section~\ref{sec:scaling}. Thus, for large $p$, CD-inspired QAOA guarantees a better upper bound on residual energy than the naive discretization approach of Binkowski et al.\ in the zero-training paradigm. {}{}

\subsection*{Comparison Between Schedules}
We also compare, in the zero-training setting, CD-inspired QAOA against Trotterized Quantum Annealing (TQA)~\cite{sack_quantum_2021}, another widely used prescriptive schedule. In the benchmarks considered here, fixed-step TQA can exhibit qualitatively different behavior: the residual energy initially decreases with $p$, reaches a minimum, and then increases or oscillates. For TQA, we derive an analytical upper bound $\bar{\epsilon}_{\mathrm{res,TQA}}(p) \ge \epsilon_{\mathrm{res,TQA}}(p)$ that displays this same non-monotonic behavior. {}{} This bound is far from tight: on the syndrome-decoding instances we test, its minimum lies far above the trivial value one, so it does not predict where the actual error is smallest. Inverting it, however, gives a depth-dependent TQA step for which TQA converges. The analysis guarantees convergence of the prescribed midpoint schedule, but the growing fixed-step TQA upper bound does not establish divergence of its actual error.

From these results, we draw the following conclusions. In the zero-training paradigm, the midpoint schedule admits a sharper sufficient upper bound than the baseline discretization analyzed here. It is expected that fully optimized parameters will achieve even better performance, but we do not have an analysis of $\epsilon_{\mathrm{res}}(p)$ for optimized parameters. At a given moderate depth, optimized parameters perform best, but the optimization quickly becomes impractical: in our benchmarks a fixed training budget stops improving the error beyond $p\approx70$, and per unit of classical compute time the untrained CD-inspired schedule reaches lower errors. The observed crossovers between schedules are empirical; the upper bounds alone do not establish a crossover or a depth at which it happens.

\subsection*{Numerical Tests}
To examine whether the observed error decay is consistent with $O(p^{-1})$ across varied energy landscapes, we first test canonical models: the asymmetric 2-qubit Ising model and combinatorial MaxCut problems on regular graphs up to depths exceeding $p = 10^7$. Beyond these canonical benchmarks, we investigate the practical utility of counterdiabatic QAOA in the challenging domain of syndrome decoding, a fundamental NP-hard task in classical and quantum error correction~\cite{lai_syndrome_2024}. In syndrome decoding, the goal is to identify a low-weight error pattern consistent with a given parity-check syndrome, which corresponds to finding the maximum-energy eigenstate of a check-based or generator-based Hamiltonian. Because parity-check Hamiltonians involve high-weight multi-qubit interactions, they serve as a demanding testbed for quantum optimization algorithms. Through comprehensive numerical simulations across classical codes ($[7,4,3]$, $[7,3,4]$ dual, and $[8,4,4]$ extended Hamming codes) and quantum codes ($[[5,1,3]]$ and $[[7,1,3]]$ Steane codes), we observe decay consistent with $O(p^{-1})$ across the tested syndrome configurations and decoder formulations. 

{}{}

\subsection*{Organization of the Manuscript}
Section~\ref{sec:prelims} reviews QAOA, the mixer and cost Hamiltonians used throughout, time discretization, and counterdiabatic (CD) driving, and defines the CD-inspired layer. Section~\ref{sec:scaling} states the assumptions and the two residual-energy bounds of Theorem~\ref{thm:main_scaling}: the baseline $O(p^{-2/3})$ bound and the CD-inspired $O(p^{-1})$ bound, together with a discussion of their scope. Section~\ref{sec:canonical} reports numerical results on the asymmetric two-qubit Ising model and on MaxCut for random regular graphs. Section~\ref{sec:decoding} applies the CD-inspired schedule to syndrome decoding of classical and quantum stabilizer codes, in check-based and generator-based formulations. Section~\ref{sec:benchmarks} compares the CD-inspired schedule with TQA and with gradient-based (Adam) optimization, including runtime comparisons and a narrow-gap study. Section~\ref{sec:discussion} places the results in the context of prior scaling analyses, and Section~\ref{sec:conclusion} concludes the paper. Some of the technical details of our derivations are provided in appendices.

\section{Background and Preliminaries} \label{sec:prelims}

\subsection{The Quantum Approximate Optimization Algorithm}\label{qaoa}

The quantum approximate optimization algorithm (QAOA) is a variational quantum algorithm for approximately solving combinatorial optimization problems~\cite{farhi_quantum_2014}. Like other variational quantum algorithms, QAOA recasts optimization as a ground-state (or extremal-eigenstate) search problem: a combinatorial cost function is encoded as a Hamiltonian, a parameterized quantum circuit prepares a trial state, and a classical optimizer adjusts the circuit parameters to minimize (or maximize) the measured energy, relying on the variational principle to guarantee that this expectation value bounds the true extremal eigenvalue. What distinguishes QAOA from a generic variational ansatz is that its circuit structure is not chosen freely, but is instead directly inspired by the adiabatic theorem of quantum mechanics~\cite{jansen_bounds_2007}. The adiabatic theorem states that a system initialized in the ground state of a Hamiltonian $H(0)$ remains arbitrarily close to the instantaneous ground state of a slowly varying Hamiltonian $H(s)$, $s \in [0,1]$, provided the evolution is slow relative to the inverse of the minimum spectral gap encountered along the path from $H(0)$ to $H(1)$. QAOA time-discretizes this idea: it alternates short evolutions under a mixing Hamiltonian $H_M$, whose ground state is easy to prepare, and a problem (cost) Hamiltonian $H_C$, whose ground state encodes the solution of interest, so that the resulting circuit approximates the adiabatic path connecting the two. In other words, QAOA is a time-discretised quantum annealing where $H(0)=H_M$ is the mixer Hamiltonian whose ground state is known and $H(1)=H_C$ is the cost Hamiltonian whose ground state we would like to know. This same methodology applies even if we intend to find out the highest state instead of the ground state. In this framework, $H(s)$ becomes 
\begin{equation}
H(s) = (1-f(s))H_M + f(s) H_C, \quad s \in [0, 1].
\end{equation}
for some interpolation function $f:[0,1]\rightarrow [0,1]$ such that $f(0) = 0$ and $f(1) = 1$. A typical choice of $f$ is the linear interpolation $f(s) = s$.

\paragraph{Notation and time variables.}
In the context of QAOA, a time-varying Hamiltonian can be described using two different timescales. One is an absolute timescale, with a time variable $t$ taking values in an interval $[0,T]$, where $T$ is the total time over which the Hamiltonian evolves. The other is a relative timescale, with a normalized time variable $s = t/T$ taking values in $[0,1]$. The interpolation between the initial mixer Hamiltonian $H_M$ and the final cost Hamiltonian $H_C$ is specified by a profile function $f:[0,1]\to[0,1]$ with $f(0)=0$, $f(1)=1$, which induces the schedule $\lambda:[0,T]\to[0,1]$, $\lambda(t)=f(t/T)$. Following standard practice, we abuse notation by writing
\begin{equation} \label{eq:Hst}
    \begin{split}
    H(s) &= (1-f(s))H_M+f(s)H_C, \\
    H(t) &= (1-\lambda(t))H_M+\lambda(t)H_C
    \end{split}
\end{equation}
the intended meaning being clear from the argument. Derivatives with respect
to $t$ are denoted by dots and derivatives with respect to $s$ by primes, so that
$\dot\lambda(t)=f'(t/T)/T$, $\dot H(t)=\dot\lambda(t)(H_C-H_M)$ and
$H'(s)=f'(s)(H_C-H_M)$. The instantaneous eigenvalues and eigenstates of $H(t)$
are denoted by $E_n(t)$ and $\ket{n(t)}$, respectively, i.e.\
$H(t)\ket{n(t)}=E_n(t)\ket{n(t)}$; again, in an abuse of notation, we use $E_n(s)$ and $\ket{n(s)}$ 
for the instantaneous eigenvalues and eigenstates, respectively, of $H(s)$.
When no confusion can arise, we suppress the argument ($s$ or $t$) in these quantities.

\subsection{Mapping an Optimization Problem to a Cost Hamiltonian}
To express a classical optimization problem in this formalism, we start with the given objective function $C(x)$ to be optimized over $n$-tuples $x=(x_1,\ldots,x_n)$ of binary variables $x_i \in \{0,1\}$, and define a cost Hamiltonian $H_C$ in such a way that the optimizer $x^{\ast}$ of $C(x)$ is encoded in one of the extremal eigenstates of $H_C$. To be precise, either a maximum-energy eigenstate or a minimum-energy eigenstate (ground state) encodes $x^*$, depending on whether $x^*$ is a maximizer or minimizer of $C(x)$. A wide range of combinatorial problems, from quadratic objectives to higher-order constraint-satisfaction costs such as the parity-check objective used in syndrome decoding, can be encoded in this way~\cite{lucas_ising_2014}. Because QAOA operates on qubits rather than classical bits, $C(x)$ must be converted into a Hamiltonian that is diagonal in the measurement basis, which is usually the computational basis. This proceeds in two steps.

\paragraph{Step 1: Binary to spin variables.}
Consider a general quadratic objective of the form
\begin{equation}
C(x) = \sum_{i<j} c_{ij}\, x_i x_j + \sum_i c_i\, x_i.
\end{equation}
Each binary variable $x_i \in \{0,1\}$ is replaced by a spin variable $z_i \in \{-1, +1\}$ through the substitution $x_i = (1 - z_i)/2$. Inserting this into $C(x)$ and expanding yields the classical Ising polynomial
\begin{equation}
C(z) = \sum_i h_i\, z_i + \sum_{i<j} J_{ij}\, z_i z_j + \text{const},
\end{equation}
where the local fields $h_i$ and couplings $J_{ij}$ are determined by the original coefficients:
\begin{equation}
J_{ij} = \frac{c_{ij}}{4}, \qquad h_i = -\frac{c_i}{2} - \sum_{j \neq i} \frac{c_{ij}}{4}.
\end{equation}

\paragraph{Step 2: Classical spins to quantum operators.}
The classical spin variables $z_i \in \{-1,+1\}$ are then promoted to the Pauli-$Z$ operators $Z_i$ acting on qubit $i$, yielding the cost Hamiltonian
\begin{equation}
H_C = \sum_i h_i Z_i + \sum_{i<j} J_{ij} Z_i Z_j + \text{const}.
\end{equation}
Since $Z_i$ is diagonal in the computational basis with eigenvalues $\pm 1$, the eigenvalues of $H_C$ on a computational-basis state $|z\rangle$ reproduce exactly $C(z)$ (up to the overall constant), so that an extremal eigenstate of $H_C$ encodes an optimal solution $x^\ast$ of the original combinatorial problem. More generally, any classical cost function over spin variables can be written as a multilinear polynomial
\begin{equation}
C(z) = \sum_{S \subseteq [n]} a_S \prod_{i \in S} z_i,
\end{equation}
where $a_S \in \mathbb{R}$ are real coefficients and the sum runs over all subsets $S$ of $[n] = \{1, \dots, n\}$ (with $a_\emptyset$ giving the constant term). The corresponding cost Hamiltonian is obtained by the direct promotion $z_i \to Z_i$:
\begin{equation}
H_C = \sum_{S \subseteq [n]} a_S \prod_{i \in S} Z_i.
\end{equation}
The quadratic case above corresponds to restricting to $|S| \le 2$, while higher-order objectives produce Hamiltonians with multi-qubit $Z$ products, as in the syndrome decoding formulation discussed below. 

\subsection{Choice of the Mixer Hamiltonian} \label{sec:mixer}

We choose the standard mixer 
\[
H_M = \sum_{i=1}^{n}X_i.
\]
This choice is motivated by its simple extremal eigenstates and its ability to
connect computational-basis configurations. The maximum-energy eigenstate of
$H_M$ is the uniform superposition
\[
|+\rangle^{\otimes n}
=
\frac{1}{\sqrt{2^n}}
\sum_{z\in\{0,1\}^n}|z\rangle,
\]
which can be prepared efficiently using single-qubit Hadamard gates.
Since the cost Hamiltonian $H_C$ is diagonal in the computational
basis, the transverse-field mixer does not, in general, commute with $H_C$ and
therefore generates transitions between different computational-basis
states. This provides the exploration of the solution space required
by QAOA, while retaining a simple and efficiently implementable
mixer Hamiltonian.

\subsection{Time-Discretization} \label{sec:tdisc}
Recall that the interpolating Hamiltonians $H(s)$ and $H(t)$ are as defined in \eqref{eq:Hst}. The corresponding continuous-time evolution is generated by the time-dependent Schr\"odinger equation
\begin{equation}
    i\frac{d}{dt}|\psi(t)\rangle
    = H(t)|\psi(t)\rangle,
\end{equation}
or, in terms of the evolution operator,
\begin{equation}
    i\frac{d}{ds}U_T(s) = T H(s)U_T(s),
    \qquad U_T(0)=I.
\end{equation}

However, such a continuous process cannot be implemented on general-purpose quantum hardware, at least not in the circuit model of quantum computation. We, therefore, discretize the process and approximate the continuous evolution by a sequence of finite-time unitary operations.
The discretization proceeds as follows. First, we discretize $T$ into $p$ time-steps; each step keeps $H(t)$ piecewise constant at a sampled value within the step. Now this $H(t)$ is also a linear combination of $H_M$ and $H_C$. Hence we further approximate it, at each layer, by alternate evolutions under $H_M$ and $H_C$ respectively. i.e., the $j$-th layer now implements the unitary  $e^{-i\beta_j H_M}e^{-i\gamma_j H_C}$.

Thus, the complete discretized evolution takes the form
\begin{equation}
    V_{\mathrm{QAOA}}
    =
    \prod_{j=1}^{p}
    e^{-i\beta_j H_M}
    e^{-i\gamma_j H_C}.
\end{equation}
The parameters $\beta_j,\gamma_j$ (called ``angles'') can be interpreted as the durations of the mixer and cost-Hamiltonian evolutions in the individual layers of the discretized annealing process. In standard QAOA these parameters are treated as independent variational parameters, whereas in the \textit{prescriptive} `counterdiabatic' schedule discussed later in Section~\ref{sec:CD-QAOA}, they are determined by taking inspiration from the physical principle of counterdiabaticity. Note that the total evolution time $T$ is now the sum $\sum_{j=1}^p (\beta_j+\gamma_j)$.

\subsection{The QAOA Ansatz} \label{sec:qaoa_ansatz}

For the purposes of our description, we will assume that our aim is to maximize the objective function $C(x)$ over $x \in \{0,1\}^n$. To this end, we start from the uniform superposition state $|\psi_0\rangle = \ket{+}^{\otimes n}$, which is the maximum-energy eigenstate of $H_M$. The level-$p$ QAOA ansatz then is 
\begin{equation}
|\psi_p(\boldsymbol{\gamma}, \boldsymbol{\beta})\rangle = \prod_{j=1}^{p} e^{-i \beta_j H_M} e^{-i \gamma_j H_C} |\psi_0\rangle.
\end{equation}
where $\boldsymbol{\beta} = {(\beta_j)}_{j=1}^p, \boldsymbol{\gamma} =  {(\gamma_j)}_{j=1}^p$ are the $2p$ variational parameters (angles). Please note that the later terms(i.e. corresponding to larger $j$) in this product act on the left of the previous terms.
The $j$-th layer has the physical interpretation of an evolution of the state, $\ket{\psi_{j-1}}$, at the input of that layer under the Hamiltonian $H_C$ for time $\gamma_j$ followed by another evolution under $H_M$ for time $\beta_j$:
$$
\ket{\psi_j} = e^{-i \beta_j H_M} e^{-i \gamma_j H_C} \ket{\psi_{j-1}}.
$$
The idea then is to choose the $2p$ parameters $\boldsymbol{\gamma}, \boldsymbol{\beta}$ so as to maximize the expectation $\langle H_C \rangle := \bra{\psi_p}H_C\ket{\psi_p}$.\footnote{To minimize $C(x)$, the idea would be to initialize the QAOA evolution in the ground state, $\ket{+}^{\otimes n}$, of $H_M = -\sum_i X_i$ and choose $\boldsymbol{\gamma}, \boldsymbol{\beta}$ to minimize $\langle H_C \rangle$.} 

In the infinite-depth limit ($p \to \infty$), Binkowski et al.~\cite{binkowski_elementary_2024} showed that, for a certain prescribed choice of angles $\beta_j,\gamma_j$ (see Theorem~\ref{thm:main_scaling}(a) in Section~\ref{sec:scaling}), the QAOA state converges exactly to the maximum-energy eigenstate of $H_C$. We show in Theorem~\ref{thm:main_scaling}(a) that the convergence scaling, measured in terms of the residual energy
\begin{equation} \label{def:e_res}
\epsilon_{\mathrm{res}}(p) = \frac{E_{\max} - \langle \psi_p | H_C | \psi_p \rangle}{|E_{\max}|},
\end{equation}
is $O(p^{-2/3})$. Empirically, a much better convergence scaling is observed when the $2p$ angles $\beta_j,\gamma_j$ are chosen so as to maximize $\langle H_C \rangle$. For large $p$, however, the optimization over $2p$ parameters becomes prohibitively expensive. This motivates the exploration of other prescriptive choices of the angles $(\beta_j,\gamma_j)$ that would avoid instance-specific optimization or training, while achieving better convergence scaling, as $p \to \infty$. We next see how the physical principle of counterdiabatic driving can help us in this regard.

\subsection{Counterdiabatic Driving and Adiabatic Gauge Potentials}\label{sec:CD-QAOA}

Counterdiabatic driving (CD) provides a framework for suppressing non-adiabatic transitions in finite-time quantum evolution by augmenting the system Hamiltonian with an additional control term. For a time-dependent Hamiltonian $H(t)$, the CD protocol introduces an auxiliary term of the form
\begin{equation} \label{eq:HCD}
H_{\mathrm{CD}}(t) = H(t) + \dot{\lambda}(t) A_\lambda(t),
\end{equation}
where $A_\lambda(t)$ is the adiabatic gauge potential (AGP) operator ~\cite{claeys_floquet-engineering_2019}, defined through its matrix elements as\footnote{Here, and hereafter, the $t$-dependence in $\ket{m}$, $\ket{n}$, $E_m$, $E_n$, $A_{\lambda}$, and $\partial_{\lambda} H$ is suppressed from the notation, for the sake of convenience.}
\begin{equation} \label{adiel}
\langle m | A_\lambda | n \rangle = i \frac{\langle m | \partial_\lambda H | n \rangle}{E_n - E_m}, \quad m \neq n.
\end{equation}
The diagonal elements of $A_\lambda$, i.e., $\langle n | A_\lambda | n \rangle$, are not fixed by the condition of adiabatic following, and may be chosen freely (see Appendix~\ref{app:agp_gauge_freedom}). A standard and convenient choice of gauge is $\langle n | A_\lambda | n \rangle = 0$ for all $n$, which corresponds to working in the adiabatic frame and ensures that the instantaneous eigenstates acquire no additional dynamical phase from the AGP.
When implemented exactly, this construction ensures that the system follows the instantaneous eigenstate of $H(t)$ even at finite driving rates. Unlike standard adiabatic evolution, which strictly requires an infinitely slow variation of the parameters ($\dot{\lambda}(t) \to 0$) to asymptotically suppress non-adiabatic transitions between distinct eigenstates, the explicit inclusion of the gauge potential $A_\lambda$ actively cancels these transition terms at the differential level. Consequently, the system can be evolved rapidly over a finite total time $T < \infty$ while remaining perfectly locked to the target instantaneous eigenstate, effectively bypassing the traditional speed limits imposed by the adiabatic theorem.

In many-body systems, however, the exact AGP is generally intractable and involves highly nonlocal operators. Practical approaches therefore rely on approximate constructions, often expressed as the following truncated expansion in nested commutators of $H$ and $\partial_\lambda H$:

\begin{equation}
A_\lambda
=
i\tilde\alpha(\lambda)[H_C,H_M],
\label{eq:agp_ansatz}
\end{equation}
where the coefficient $\tilde\alpha(\lambda)$ is determined by minimizing the
AGP action within the chosen operator ansatz
\cite{kolodrubetz_geometry_2017}.
 
\subsection{Time-discretized Counterdiabatic QAOA}
The connection between QAOA and continuous-time dynamics can be made precise by interpreting each QAOA layer as a Trotterized time step of an effective Hamiltonian. In particular, for smooth schedules, QAOA approximates evolution under a time-dependent Hamiltonian interpolating between $H_M$ and $H_C$. Now let $\mathcal{Z}_j$ be the generator corresponding to the $j$-th layer; in other words, $e^{-i\mathcal{Z}_j}$ is the unitary transformation implemented by layer $j$. Expanding the layer using the Baker–Campbell–Hausdorff (BCH) formula yields a nested commutator series for the generator $\mathcal{Z}_j$ for the $j$-th layer, of the form 
\begin{align*}
\mathcal{Z}_j = \gamma_j H_C + \beta_j H_M + \frac{i\gamma_j\beta_j}{2}& [H_C, H_M] \\
& + \, O((|\beta_j|+|\gamma_j|)^3),
\end{align*}
where higher-order terms are suppressed for sufficiently small angles. Crucially, the leading correction term is proportional to the commutator $[H_C, H_M]$. {}{}

As shown in \cite{wurtz_counterdiabaticity_2022}, this commutator term matches the structure of the lowest-order adiabatic gauge potential, implying that the intrinsic Trotter “error” in QAOA can act as an effective counterdiabatic correction. Rather than being detrimental, this term can suppress diabatic transitions arising from finite-depth discretization.

The leading commutator can be represented by the auxiliary Hamiltonian
{}{} {}{}
\begin{equation}\label{tilde_hcd}
\tilde H_{\mathrm{eff}}(t)
=
H(t)
+
i\,\kappa(t)[H_C,H_M],
\end{equation}
where
\begin{equation}
\begin{split}
\kappa(t)=\sigma(t)+\dot{\lambda}(t)\tilde\alpha(\lambda(t)).
\end{split}
\end{equation}
and $\sigma(t)$ is an auxiliary counterdiabatic control parameter, and
$\tilde\alpha(\lambda(t))$ specifies the coefficient of the lowest-order
adiabatic gauge-potential ansatz. The coefficient $\kappa(t)$ is fixed below by matching the leading BCH commutator. This matches the AGP operator structure, without requiring its coefficient to be an exact or variationally optimal AGP coefficient.

Let $\tau=T/p$ be the evolution time assigned to each layer, so that
$\beta_j+\gamma_j=\tau$. This restriction is specific to the prescribed
schedule considered here. Set $t_j=(j-\tfrac12)\tau$ and
$\lambda_j=\lambda(t_j)$. Matching the layer generator through order
$\tau^2$ gives
\begin{equation}\label{match}
\begin{split}
 \gamma_j=\tau\lambda_j,\qquad & \beta_j=\tau(1-\lambda_j),\\
 \frac{\gamma_j\beta_j}{2}&=\tau\kappa_j.
\end{split}
\end{equation}
Here all coefficients are sampled at the midpoint:
\begin{equation}
 \sigma_j=\sigma(t_j),\qquad
 \tilde\alpha_j=\tilde\alpha(\lambda_j).
\end{equation}
Thus the matching condition is
\begin{equation}\label{kappa_res}
 \kappa_j=\sigma_j+\dot\lambda(t_j)\tilde\alpha_j
          =\frac{\beta_j\gamma_j}{2\tau}.
\end{equation}
In continuous time this defines the comparison Hamiltonian
\begin{equation}\label{hcd}
 F_\tau(t)=H(t)
 +i\tau\frac{(1-\lambda(t))\lambda(t)}{2}[H_C,H_M].
\end{equation}
This is the Hamiltonian $F_\tau$ used in Section~\ref{sec:scaling}, and is
distinct from the exact transitionless Hamiltonian in Eq.~\eqref{eq:HCD}.
The matching is accurate through second order in $\tau$; time variation
within a layer contributes to the remaining local error.

\section{Convergence Scaling Analysis}\label{sec:scaling}

We derive residual-energy bounds for two prescribed QAOA schedules.
The analysis has two ingredients: a bound on the amplitude outside the
optimal eigenspace, and a spectral argument that converts this amplitude
bound into an energy bound. For the baseline schedule, we compare the
circuit with the original adiabatic path. For the midpoint schedule, we
instead compare it with a nearby, step-size-dependent Hamiltonian that
incorporates the leading commutator generated by each QAOA layer.

\subsection{Setup and main result}

We use the maximization convention of Section~\ref{sec:qaoa_ansatz}.
Let $H_M$ and $H_C$ be fixed Hermitian operators on a finite-dimensional
Hilbert space, and let
\begin{equation}
 H(s)=(1-f(s))H_M+f(s)H_C,\qquad 0\le s\le1.
\end{equation}
Physical time is $t=Ts$, and $\lambda(t)=f(t/T)$. Throughout this section,
we make the following assumptions.
\begin{enumerate}
\item \textbf{Bounded Hamiltonians.} There is a constant $\Lambda>0$ such
that $\|H_M\|,\|H_C\|\le\Lambda$.
\item \textbf{Isolated target eigenstate.} The largest eigenvalue
$E_{\max}(s)$ of $H(s)$ is nondegenerate for every $s\in[0,1]$, and
\begin{equation}
 \Delta:=\min_{s\in[0,1]}\bigl(E_{\max}(s)-E_2(s)\bigr)>0,
\end{equation}
where $E_2(s)$ is the second-largest eigenvalue. The normalized initial
state $|\psi_0\rangle$ is the top eigenstate of $H_M$.
\item \textbf{Fixed smooth profile.} The function
$f\in C^2([0,1];[0,1])$ is independent of $T$ and $p$, satisfies
$f(0)=0$, $f(1)=1$, and obeys $|f'|\le L_f$, $|f''|\le M_f$.
\end{enumerate}
All asymptotic statements below concern $p\to\infty$ for a fixed problem
instance and profile. Their constants may depend on $\Lambda$, $\Delta$,
$L_f$, and $M_f$.

Let $P(s)$ project onto the top eigenstate of $H(s)$ and write
$P_0:=P(1)$, retaining the notation for the final optimal projector used
elsewhere in the manuscript. Set $E_{\max}:=E_{\max}(1)$,
let $E_{\min}$ be the smallest eigenvalue of $H_C$, and assume
$E_{\max}\ne0$. For a normalized circuit output $|\psi_p\rangle$, we define
the \emph{state error} $\epsilon_{\mathrm{state}}(p)$, the norm of the
component of $|\psi_p\rangle$ outside the optimal eigenspace, and recall
from Eq.~\eqref{def:e_res} the \emph{residual energy}
$\epsilon_{\mathrm{res}}(p)$, the gap between the optimal energy and the
circuit energy relative to $|E_{\max}|$:
\begin{align}
 \epsilon_{\mathrm{state}}(p)&=\|(I-P_0)|\psi_p\rangle\|,\\
 \epsilon_{\mathrm{res}}(p)&=
 \frac{E_{\max}-\langle\psi_p|H_C|\psi_p\rangle}{|E_{\max}|}.
\end{align}
If an approximation ratio is desired, we use
$R(p):=1-\epsilon_{\mathrm{res}}(p)$. For $E_{\max}>0$, this agrees with
$R(p)=\langle\psi_p|H_C|\psi_p\rangle/E_{\max}$.

For $p$ layers, set $\tau=T/p$ and use the layer convention
\begin{equation}\label{eq:scaling_layer}
 V_j=e^{-i\beta_jH_M}e^{-i\gamma_jH_C},\qquad
 V_p\cdots V_1|\psi_0\rangle=|\psi_p\rangle.
\end{equation}
Thus, later layers act on the left.

\begin{theorem}[Residual-energy bounds for prescribed schedules]
\label{thm:main_scaling}
Under Assumptions~1 and 2, the following bounds hold.
\begin{enumerate}[label=(\alph*),ref=\thetheorem(\alph*),leftmargin=*]
\item\label{1a} \textbf{Baseline discretization.}
For the linear profile $f(s)=s$, take
\begin{equation}
 \beta_j=\tau(1-j/p),\qquad \gamma_j=\tau j/p.
\end{equation}
Choosing $T=c_{\mathrm{base}}p^{1/3}$, for any fixed
$c_{\mathrm{base}}>0$, gives
\begin{equation}
 \epsilon_{\mathrm{state}}(p)=O(p^{-1/3}),\qquad
 \epsilon_{\mathrm{res}}(p)=O(p^{-2/3}).
\end{equation}
\item\label{1b} \textbf{Midpoint, CD-inspired discretization.}
For a profile satisfying Assumption 3, let
$t_j=(j-\tfrac12)\tau$ and take
\begin{equation}
 \beta_j=\tau\bigl(1-\lambda(t_j)\bigr),\qquad
 \gamma_j=\tau\lambda(t_j).
\end{equation}
Choosing $T=c_{\mathrm{CD}}p^{1/2}$, for any fixed
$c_{\mathrm{CD}}>0$, gives
\begin{equation}
 \epsilon_{\mathrm{state}}(p)=O(p^{-1/2}),\qquad
 \epsilon_{\mathrm{res}}(p)=O(p^{-1}),
\end{equation}
provided that $p$ is large enough that
$\tau\Lambda\le\xi$ and $\tau\Lambda^2\le\Delta$, where
$\xi\in(0,\log2)$ is fixed.
\end{enumerate}
\end{theorem}

Part (a) gives the baseline rate obtained by bounding path discretization
and first-order product-formula errors separately, in the spirit of
Ref.~\cite{binkowski_elementary_2024}. Part (b) uses the commutator
interpretation of QAOA developed in Ref.~\cite{wurtz_counterdiabaticity_2022}.
The comparison is between sufficient upper bounds. It does not establish
that either exponent is tight, or that one circuit has smaller error at
every depth.

\subsection{From state error to residual energy}

We first establish a relation used in both parts of the theorem.
Write $|\psi_p\rangle=P_0|\psi_p\rangle+|\psi_\perp\rangle$, where
$|\psi_\perp\rangle=(I-P_0)|\psi_p\rangle$. Since
$(E_{\max}I-H_C)P_0=0$, we have
\begin{equation}
 E_{\max}-\langle\psi_p|H_C|\psi_p\rangle
 =\langle\psi_\perp|(E_{\max}I-H_C)|\psi_\perp\rangle.
\end{equation}
The operator in this quadratic form is positive semidefinite and bounded
above by $(E_{\max}-E_{\min})I$. Consequently,
\begin{equation}\label{statetores}
 0\le\epsilon_{\mathrm{res}}(p)
 \le\frac{E_{\max}-E_{\min}}{|E_{\max}|}
       \epsilon_{\mathrm{state}}(p)^2.
\end{equation}
Thus an $O(p^{-a})$ bound on the state error implies an
$O(p^{-2a})$ bound on residual energy. This relation itself also holds
when the optimal eigenspace is degenerate.

\subsection{Baseline: comparison with the adiabatic path}

\begin{lemma}[Adiabatic error bound]\label{lem:adiabatic}
Let $U_T(s)$ solve $i\partial_s U_T(s)=TH(s)U_T(s)$ with $U_T(0)=I$.
Under Assumptions 1--3,
\begin{equation}
 \|(I-P(s))U_T(s)P(0)\|\le\frac{C_A}{T},
\end{equation}
uniformly for $s\in[0,1]$, where, with $D:=\|H_C-H_M\|$,
\begin{equation}
 C_A=\frac{(2L_f+M_f)D}{\Delta^2}
       +\frac{7L_f^2D^2}{\Delta^3}.
\end{equation}
In particular, for $f(s)=s$,
$C_A=2D/\Delta^2+7D^2/\Delta^3$.
\end{lemma}
\begin{proof}
{}
{}
Let $P(s)$ be the projector onto the top eigenvector of $H(s)${}{}. By
Assumption~2 this eigenvalue is non-degenerate and separated from the rest
of the spectrum by a gap $g(s)\ge\Delta$. Theorem~3 of Jansen, Ruskai, and
Seiler~\cite{jansen_bounds_2007} bounds $\|(I-P(s))U_T(s)P(0)\|$ in terms of
$\|H'\|$, $\|H''\|$ and $g$. The theorem holds for any part of the spectrum
separated by a gap, so it covers the top eigenvalue as well as the ground
state. Inserting $\|H'\|\le L_fD$, $\|H''\|\le M_fD$ and $g\ge\Delta$ gives
$C_A$. Appendix~\ref{app:adia} gives the full derivation, including the check
of the theorem's hypotheses and the bounds on the projector derivatives.
\end{proof}

\begin{proof}[Proof of Theorem~\ref{thm:main_scaling}(a)]\label{proof1a}
Let $a_j=(j-1)\tau$, $b_j=j\tau$, and freeze the linear path at the
right endpoint of each interval:
\begin{equation}
 W_j=e^{-i\tau H(b_j)},\qquad V_{\mathrm{path}}=W_p\cdots W_1.
\end{equation}
Adding and subtracting $U_T(1)$ and $V_{\mathrm{path}}$ gives
\begin{equation}
 \epsilon_{\mathrm{state}}
 \le\frac{C_A}{T}+\epsilon_D+\epsilon_{\mathrm{Trot}},
\end{equation}
where $\epsilon_D=\|U_T(1)-V_{\mathrm{path}}\|$ and
$\epsilon_{\mathrm{Trot}}=\|V_{\mathrm{path}}-V_p\cdots V_1\|$.
To compare the two products, replace each $A_j$ by $B_j$, one factor
at a time. At step $j$, the difference contains $A_j-B_j$ multiplied
on either side by unitary factors, so its operator norm is
$\|A_j-B_j\|$. The triangle inequality then gives
$$
\bigl\|A_p\cdots A_1-B_p\cdots B_1\bigr\|
\leq \sum_{j=1}^{p}\|A_j-B_j\|.
$$

\paragraph{Path discretization.}
Let $U(b_j,a_j)$ be the exact propagator under $H(t)$ on interval $j$.
Duhamel's formula is the variation-of-parameters identity for propagators
(see, e.g., Ref.~\cite{childs_theory_2021}): If $U_A$ and $U_B$ are generated
by Hermitian Hamiltonians $A(t)$ and $B(t)$, respectively, with the
convention $i\partial_tU_A(t,a)=A(t)U_A(t,a)$ and initial value
$U_A(a,a)=U_B(a,a)=I$, then
\begin{equation}\label{eq:duhamel}
\begin{split}
 &U_A(b,a)-U_B(b,a)\\
 &\quad=-i\int_a^b U_A(b,t)\\
 &\qquad\quad\times\bigl(A(t)-B(t)\bigr)U_B(t,a)\,dt.
\end{split}
\end{equation}
This follows by integrating the derivative of $U_A(b,t)U_B(t,a)$.
Since the propagators are unitary, their norm difference is at most
$\int_a^b\|A(t)-B(t)\|\,dt$.
Taking $A(t)=H(t)$, $B(t)=H(b_j)$ and using $\|\dot H\|=D/T$ gives
\begin{equation}
 \|U(b_j,a_j)-W_j\|
 \le\int_{a_j}^{b_j}\|H(t)-H(b_j)\|\,dt
 \le\frac{D\tau^2}{2T}.
\end{equation}
Summing over the $p$ intervals and using $\tau=T/p$ gives
\begin{equation}\label{eq:epsD}
 \epsilon_D\le p\cdot\frac{D\tau^2}{2T}=\frac{DT}{2p}=\frac{D\tau}{2}.
\end{equation}
The factor $1/T$ in the physical-time derivative cancels only one of the
two factors of $T$ in $\tau^2$, so the path error grows linearly with the
runtime at fixed depth.

\paragraph{Product-formula error.}
Set $x_j=j/p$. The first-order product-formula bound gives
\begin{align}
 \|V_j-W_j\|
 &\le\frac{\tau^2}{2}x_j(1-x_j)\|[H_M,H_C]\|\nonumber\\
 &\le\frac{\tau^2}{8}\|[H_M,H_C]\|.
\end{align}
Therefore, writing $B_{\mathrm{base}}:=\|[H_M,H_C]\|/8$,
\begin{equation}\label{eq:epsTrot}
 \epsilon_{\mathrm{Trot}}\le B_{\mathrm{base}}\frac{T^2}{p}.
\end{equation}
Combining the bounds,
\begin{equation}
 \epsilon_{\mathrm{state}}(T,p)
 \le\frac{C_A}{T}+\frac{DT}{2p}
       +B_{\mathrm{base}}\frac{T^2}{p}.
\end{equation}
For $T=c_{\mathrm{base}}p^{1/3}$, the first and third terms are
$O(p^{-1/3})$ and the path term is $O(p^{-2/3})$, which proves the
claimed state-error bound. If $B_{\mathrm{base}}>0$, the first and third terms are minimized at
\begin{equation}
 T_\star=\left(\frac{C_Ap}{2B_{\mathrm{base}}}\right)^{1/3},
\end{equation}
giving
\begin{align*}
 \epsilon_{\mathrm{state}}(p) \ & \le \ \frac{3(C_A^2B_{\mathrm{base}})^{1/3}}{2^{2/3}}p^{-1/3} \notag \\
       & \ \ \ +\, \frac{D}{2}\left(\frac{C_A}{2B_{\mathrm{base}}}\right)^{1/3}p^{-2/3}.
\end{align*}
Equation~\eqref{statetores} proves the residual-energy bound.
\end{proof}

We next quantify the convergence rate of the discretization construction used in the proof of Theorem~12 of Binkowski et al.~\cite{binkowski_elementary_2024},\footnote{In the schedule displayed in the proof of Theorem~12 of Ref.~\cite{binkowski_elementary_2024}, the interpolation coefficient appears as $jT/m$ and the depth as $n^m$; the interpolation coefficient is the fraction of the runtime elapsed, so it should be $j/m$, while the index ranges $j\in[m]$, $k\in[n]$ give $p=nm$ layers. Corollary~\ref{cor:general_n} uses these corrections to align the displayed schedule with the adiabatic path and layer count used in the proof.} under our uniform-gap assumption.

\begin{corollary}[Several Trotter slices per path interval]
\label{cor:general_n}
Let $p=nm$, with $m$ outer intervals and $n$ product-formula slices per
interval. For the linear profile, use
\begin{equation}
 \beta_{jk}=\frac{T}{p}(1-j/m),\qquad
 \gamma_{jk}=\frac{T}{p}j/m,
\end{equation}
for $j=1,\ldots,m$ and $k=1,\ldots,n$. The parameter vectors are $\boldsymbol{\beta} = (\beta_{11},\ldots,\beta_{1n}, \beta_{21},\ldots, \beta_{2n}, \ldots, \beta_{m1},\ldots, \beta_{mn})$ and $\boldsymbol{\gamma} = (\gamma_{11},\ldots,\gamma_{1n}, \gamma_{21}, \ldots, \gamma_{2n}, \ldots, \gamma_{m1}, \ldots, \gamma_{mn})$. Under Assumptions 1--3,
\begin{equation}\label{eq:gen_n_bound}
 \epsilon_{\mathrm{state}}
 \le\frac{C_A}{T}+\frac{DTn}{2p}
       +B_{\mathrm{base}}\frac{T^2}{p}.
\end{equation}
Taking $T\propto p^{1/3}$ yields
\begin{equation}
 \epsilon_{\mathrm{res}}(p)=O\bigl(p^{-2/3}+n^2p^{-4/3}\bigr).
\end{equation}
In particular, the $O(p^{-2/3})$ bound holds for $n=O(p^{1/3})$.
\end{corollary}
\begin{proof}
Applying Eq.~\eqref{eq:epsD} with $m$ intervals of duration $T/m$, the path estimate is $DT/(2m)=DTn/(2p)$. The total product-formula error
is still bounded by $B_{\mathrm{base}}T^2/p$, because there are $p$
slices of duration $T/p$. Apply Eq.~\eqref{statetores}.
\end{proof}

\subsection{Midpoint schedule: comparison with an effective path}

The leading product-formula correction can be incorporated into the
continuous comparison Hamiltonian. With the layer order in
Eq.~\eqref{eq:scaling_layer}, the BCH expansion is
\begin{align}
 \log V_j = -i \tau H(t_j) + \frac{\tau^2}{2}\lambda(t_j)&(1-\lambda(t_j))[H_C,H_M] \notag \\
       & +\, O(\tau^3). \label{eq:scaling_bch}
\end{align}
Accordingly, define
\begin{equation}\label{eq:scaling_effective}
 F_\tau(t):=H(t)+\frac{i\tau}{2}
       \lambda(t)(1-\lambda(t))[H_C,H_M].
\end{equation}
The plus sign follows from the specified layer order; reversing the order
reverses this sign. The operator $F_\tau$ is Hermitian. It is a modified
comparison Hamiltonian with the leading AGP commutator structure, rather
than the exact transitionless Hamiltonian. In particular, exact
counterdiabatic following is not assumed.

\begin{lemma}[Uniform adiabatic bound for the effective path]
\label{lem:cd-adiabatic}
Let $\tau\Lambda^2\le\Delta$, and let $U_{\tau,T}(t)$ solve
$i\partial_tU_{\tau,T}(t)=F_\tau(t)U_{\tau,T}(t)$ with $U_{\tau,T}(0)=I$.
Then
\begin{equation}
 \|(I-P_0)U_{\tau,T}(T)|\psi_0\rangle\|
 \le\frac{C_{A,\mathrm{CD}}(\tau)}{T},
\end{equation}
where, setting $\Gamma_\tau=D+\tau\Lambda^2$ and
$\Delta_\tau=\Delta-\tau\Lambda^2/2$,
\begin{align}
 C_{A,\mathrm{CD}}(\tau)
 &=\frac{(2L_f+M_f)\Gamma_\tau+2\tau\Lambda^2L_f^2}
          {\Delta_\tau^2}\nonumber\\
 &\quad+\frac{7L_f^2\Gamma_\tau^2}{\Delta_\tau^3}.
\end{align}
For $0\le\tau\le\tau_0$ with $\tau_0\Lambda^2\le\Delta$, this constant
has a finite upper bound $\overline C_A$ independent of $T$ and $p$.
\end{lemma}
\begin{proof}
Since $\|[H_C,H_M]\|\le2\Lambda^2$,
$\|F_\tau-H\|\le\tau\Lambda^2/4$. Weyl's inequality therefore gives
a top spectral gap of at least $\Delta_\tau\ge\Delta/2$.
Writing $\widehat F_\tau(s)=F_\tau(Ts)$, differentiation gives
\begin{align}
 \|\widehat F_\tau'\|&\le L_f\Gamma_\tau,\\
 \|\widehat F_\tau''\|&\le M_f\Gamma_\tau+2\tau\Lambda^2L_f^2.
\end{align}
Apply the explicit bound in Theorem 3 of
Ref.~\cite{jansen_bounds_2007} for each fixed $\tau$.
The same derivative bounds and the same lower bound on the gap hold for every $0\leq\tau\leq\tau_0$. We can therefore use one constant throughout this range. Finally,
$F_\tau(0)=H_M$ and $F_\tau(T)=H_C$, so the initial and final target
projectors are exactly those of the original problem.
\end{proof}

\begin{proof}[Proof of Theorem~\ref{thm:main_scaling}(b)]\label{proof1b}
Let $a_j=(j-1)\tau$, $b_j=j\tau$, $t_j=(a_j+b_j)/2$, and let
$W_j^{\mathrm{eff}}$ denote exact evolution under $F_\tau(t)$ on
$[a_j,b_j]$. Inserting $U_{\tau,T}(T)$ gives
\begin{equation}
 \epsilon_{\mathrm{state}}
 \le\frac{\overline C_A}{T}
       +\sum_{j=1}^p\|V_j-W_j^{\mathrm{eff}}\|.
\end{equation}

Fix $\tau_0>0$ with $\tau_0\Lambda\le\xi$ and $\tau_0\Lambda^2\le\Delta$.
We show that each summand is at most $B_{\mathrm{CD}}\tau^3$, with
$B_{\mathrm{CD}}$ independent of $p$ and $T$ for $T\ge1$ and
$0<\tau\le\tau_0$.

\paragraph{Matching the frozen effective Hamiltonian.}
Equation~\eqref{eq:scaling_bch} agrees with
$-i\tau F_\tau(t_j)$ through order $\tau^2$. Taylor expansion of the
two exponentials therefore gives
\begin{equation}
 \|V_j-e^{-i\tau F_\tau(t_j)}\|\le B_{\mathrm{split}}\tau^3.
\end{equation}

An explicit choice of $B_{\mathrm{split}}$ is given in Appendix~\ref{app: rem}.
A uniform $B_{\mathrm{split}}$ exists because $\lambda(t_j)\in[0,1]$,
the Hamiltonians are bounded, and $\tau$ ranges over a fixed bounded
interval. The expansions of $V_j$ and $e^{-i\tau F_\tau(t_j)}$ have the same terms through $\tau^2$. Their difference is $O(\tau^3)$. This is matching to second order, not an exact identity
between the integrated generators.

\paragraph{Time variation within an interval.}
For completeness, define bounds on physical-time derivatives by
\begin{align}
 B_0&:=\Lambda+\tau_0\Lambda^2/4,\\
 M_1&:=L_f(D+\tau_0\Lambda^2)/T,\\
 M_2&:=\bigl(M_f(D+\tau_0\Lambda^2)
                 +2\tau_0\Lambda^2L_f^2\bigr)/T^2.
\end{align}
Then $\|F_\tau\|\le B_0$, $\|\dot F_\tau\|\le M_1$, and
$\|\ddot F_\tau\|\le M_2$. A midpoint Duhamel estimate gives
\begin{equation}\label{eq:scaling_midpoint}
 \|W_j^{\mathrm{eff}}-e^{-i\tau F_\tau(t_j)}\|
 \le\left(\frac{M_2}{24}+\frac{B_0M_1}{6}\right)\tau^3.
\end{equation}
To see this, expand
$F_\tau(t)-F_\tau(t_j)=(t-t_j)\dot F_\tau(t_j)+Q(t)$, with
$\|Q(t)\|\le M_2(t-t_j)^2/2$, in Duhamel's formula.
The remainder integrates to at most $M_2\tau^3/24$.
For the linear term, let $U_F(b,t)$ denote the propagator under $F_\tau$
and set
\[
 L_j(t)=U_F(b_j,t)\dot F_\tau(t_j)e^{-i(t-a_j)F_\tau(t_j)}.
\]
Differentiation gives $\|L_j'(t)\|\le2B_0M_1$.
The term containing $L_j(t_j)$ is proportional to $t-t_j$. Its integrals over the two halves of the interval cancel. And
$\|L_j(t)-L_j(t_j)\|\le2B_0M_1|t-t_j|$.
Using $\int_{a_j}^{b_j}(t-t_j)^2dt=\tau^3/12$ gives the second term
in Eq.~\eqref{eq:scaling_midpoint}.
This estimate includes the time dependence of the commutator coefficient.

Since $T\ge1$, the coefficient in Eq.~\eqref{eq:scaling_midpoint} is
uniformly bounded. Adding the two error bounds for one layer gives at most
$B_{\mathrm{CD}}\tau^3$. Summing over all $p$ layers gives at most
$pB_{\mathrm{CD}}\tau^3=B_{\mathrm{CD}}T^3/p^2$, since $\tau=T/p$.
Adding the adiabatic error along $F_\tau$ then gives
\begin{equation}
 \epsilon_{\mathrm{state}}(T,p)
 \le\frac{\overline C_A}{T}
       +B_{\mathrm{CD}}\frac{T^3}{p^2}.
\end{equation}
Taking $T=c_{\mathrm{CD}}p^{1/2}$ proves
$\epsilon_{\mathrm{state}}(p)=O(p^{-1/2})$. For positive constants, the
displayed upper bound is minimized at
\begin{equation}
 T_\star=\left(\frac{\overline C_A}{3B_{\mathrm{CD}}}\right)^{1/4}p^{1/2},
\end{equation}
and its value there is
\begin{equation}
 \frac{4}{3^{3/4}}\overline C_A^{3/4}B_{\mathrm{CD}}^{1/4}p^{-1/2}.
\end{equation}
Because $\tau=T/p=O(p^{-1/2})$, all small-step conditions hold for
sufficiently large $p$. Equation~\eqref{statetores} completes the proof.
\end{proof}

\subsection{Interpretation and scope}

The comparison Hamiltonian $F_\tau$ includes the leading commutator
term generated by each midpoint layer. The error in approximating
evolution under $F_\tau$ is therefore $O(\tau^3)$ per layer and at most
$O(p\tau^3)=O(T^3/p^2)$ over the full circuit. The adiabatic error
along $F_\tau$ is $O(1/T)$. Choosing $T\propto\sqrt{p}$ makes both
contributions to the state error $O(p^{-1/2})$. Since the residual
energy is bounded by a constant times the square of the state error,
the prescribed angles give an $O(p^{-1})$ residual-energy bound
without variational optimization.

The proof does not require the commutator coefficient to equal an exact
or variationally optimal AGP coefficient. Indeed, the angles in part (b)
are also those of a midpoint-sampled first-order annealing product
formula with the specified depth-dependent runtime. Thus this argument
does not, by itself, establish an advantage unique to counterdiabatic
parameter selection over every other annealing prescription. Nor does
a decreasing upper bound imply that the actual error is monotone in $p$.

The nondegeneracy assumption applies at both endpoints as well
as along the path. Problems with degenerate optimal eigenspaces require
an extension to an isolated spectral band, with control of its gap and
dimension. An exception is a degeneracy removed by symmetry: if unitaries commuting with $H_M$ and $H_C$ fix $|\psi_0\rangle$, the circuit stays in the subspace of states invariant under them, and the theorem applies to $H_M$ and $H_C$ restricted to that subspace, with $\Delta$ the gap there. We use this for MaxCut in Section~\ref{sec:canonical}. The theorem as stated also does not provide constants uniform
in problem size or across families whose minimum gap tends to zero.

Finally, we point out that, for the same profile and runtime, the bound in Theorem~\ref{thm:main_scaling}(b) also holds if each layer samples the right endpoint. To see this, let $U_{\rm mid}$ and $U_{\rm right}$ denote the two circuit unitaries. Moving the sample from $(j-\tfrac12)/p$ to $j/p$ changes each angle by at most $\tau L_f/(2p)$. Since $\|e^{-iaH}-e^{-ibH}\|\le |a-b|\,\|H\|$, telescoping over the layers gives
\[
 \|U_{\rm right}-U_{\rm mid}\|
 \le \frac{\tau L_f}{2}(\|H_M\|+\|H_C\|)
 \le \Lambda L_f T/p .
\]
At $T=c\sqrt p$ this difference is $O(p^{-1/2})$. By the triangle inequality the right-endpoint circuit therefore has state error $O(p^{-1/2})$, and Eq.~\eqref{statetores} gives residual energy $O(p^{-1})$. For the linear profile this is precisely the sampling rule of part~(a), now run at $T=c\sqrt p$.

\section{Numerical Tests on Canonical Models}\label{sec:canonical}

We now examine the theoretical $O(p^{-1})$ residual energy scaling derived in Section \ref{proof1b}, asking whether it holds across diverse physical and combinatorial energy landscapes. To do this, {}{} we first evaluate time-discretized counterdiabatic QAOA on two canonical models: the asymmetric 2-qubit Ising model and MaxCut on random regular graphs.

\subsection{Asymmetric 2-Qubit Ising Model}

We consider the asymmetric two-qubit Ising cost Hamiltonian
\begin{equation}\label{asym_is_ham}
H_C = Z_0 Z_1 + 0.3\,Z_0 + 0.8\,Z_1 ,
\end{equation}
with mixer $H_M = -(X_0 + X_1)$ and initial state $|{+}{+}\rangle$, the ground
state of $H_M$. Minimizing $H_C$ with this mixer is equivalent to maximizing $-H_C$ with $H_M=X_0+X_1$, the convention of Theorem~\ref{thm:main_scaling}: the two circuits are complex conjugates of each other and give the same energies, and the relevant gap becomes $E_1-E_0$. In the computational basis
$H_C=\mathrm{diag}(2.1,-1.5,-0.5,-0.1)$, so the unique minimum $E_{\min}=-1.5$ is
attained at $|01\rangle$; the unequal local fields remove the $Z_2$ degeneracy.
We use the CD-inspired schedule $\gamma_k=\tau\lambda_k$,
$\beta_k=\tau(1-\lambda_k)$ with the midpoint values $\lambda_k=(k-\tfrac12)/p$ of Theorem~\ref{thm:main_scaling}(b), $\tau=T/p$ and $T=\sqrt{p}$,
and report $\epsilon_{\mathrm{res}}(p)=(\langle\psi_p|H_C|\psi_p\rangle-E_{\min})/|E_{\min}|$ from a state-vector simulation up to $p\approx1.7\times10^{7}$.
{}{}{}

\begin{figure}[htbp]
    \centering
    \includegraphics[width=\linewidth]{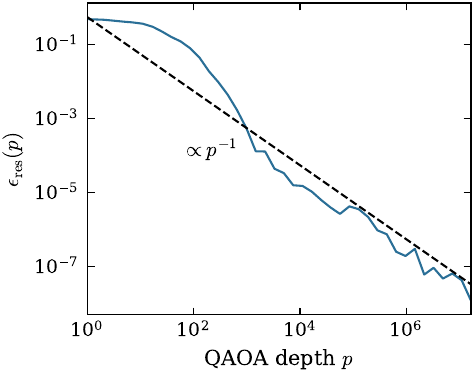}
    \caption{CD-QAOA residual energy $\epsilon_{\mathrm{res}}(p)$ on the asymmetric two-qubit Ising model of Eq.~\eqref{asym_is_ham}, up to depth $p\approx1.7\times10^{7}$ ($T=\sqrt{p}$), on a log--log scale. After a steep drop around $p\approx10^{3}$, $\epsilon_{\mathrm{res}}$ follows $p^{-1}$ (dashed line); the small oscillations come from coherent oscillations of the excited-state amplitude, sampled at discrete depths.{}{}. {}{}}
    \label{fig:ising}
\end{figure}

As shown in Figure~\ref{fig:ising}, after an initial transient the residual energy decays as $p^{-1}$: for $p\geq10^{3}$, $p\,\epsilon_{\mathrm{res}}(p)$ stays between $0.12$ and $0.47$, and a least-squares fit over $p\geq10^{5}$ gives an exponent of $-1.03$. This is consistent with the $O(p^{-1})$ bound of Theorem~\ref{thm:main_scaling}(b) and supports the picture that the CD-inspired schedule suppresses non-adiabatic transitions in this model. {}{}

\subsection{Combinatorial Optimization: MaxCut on Regular Graphs}
{}{}
To test the scaling on NP-hard combinatorial optimization, we next consider MaxCut on random 3-regular graphs $G=(V,E)$ with
$n=|V|\in\{4,6,8,10\}$. The cost
Hamiltonian is
\begin{equation}
H_C = -\sum_{(i,j)\in E} Z_i Z_j ,
\end{equation}
whose maximum eigenvalue $E_{\max}$ corresponds to the maximum cut,
$C_{\max}=(|E|+E_{\max})/2$. Since $H_C$ is unchanged by flipping all spins, its maximum is always at least twofold degenerate (a cut and its complement). These two states, however, are not both reachable. Flipping all spins, $F=\prod_i X_i$, leaves each $X_i$ unchanged and changes the sign of each $Z_i$, so it leaves $H_M$ and every term $Z_iZ_j$ of $H_C$ unchanged; likewise, relabelling the qubits by an automorphism of the graph (a vertex relabelling that maps edges to edges) only permutes the terms of $H_M$ and of $H_C$. Each such symmetry $S$ therefore commutes with $H_M$ and $H_C$, and hence with every QAOA layer, and it leaves $|{+}\rangle^{\otimes n}$ unchanged. If $S|\psi\rangle=|\psi\rangle$, then $S\,V_j|\psi\rangle=V_jS|\psi\rangle=V_j|\psi\rangle$, so the state after every layer is again invariant under all these symmetries: the circuit stays in this \emph{symmetric sector} for any angles (Appendix~\ref{app:spectra}). In the symmetric sector a cut and its complement appear only through their symmetric combination, so Assumption~2 is needed only there (Section~\ref{sec:scaling}). We generated ten random graphs per size and retained those whose maximum is nondegenerate in this sector, as Theorem~\ref{thm:main_scaling} requires; this excluded three graphs at $n=10$, each of which has two maximum cuts not related by any of these symmetries. The mixer is $H_M=\sum_{i=1}^{n}X_i$ with initial
state $|{+}\rangle^{\otimes n}$. We apply the CD-inspired schedule with the midpoint values $\lambda_k=(k-\tfrac12)/p$ of Theorem~\ref{thm:main_scaling}(b) and $T=\sqrt{p}$ up to circuit depths of $p = 14,743,109$.{}{}{}{}

\begin{figure}[htbp]
    \centering
    \includegraphics[width=\linewidth]{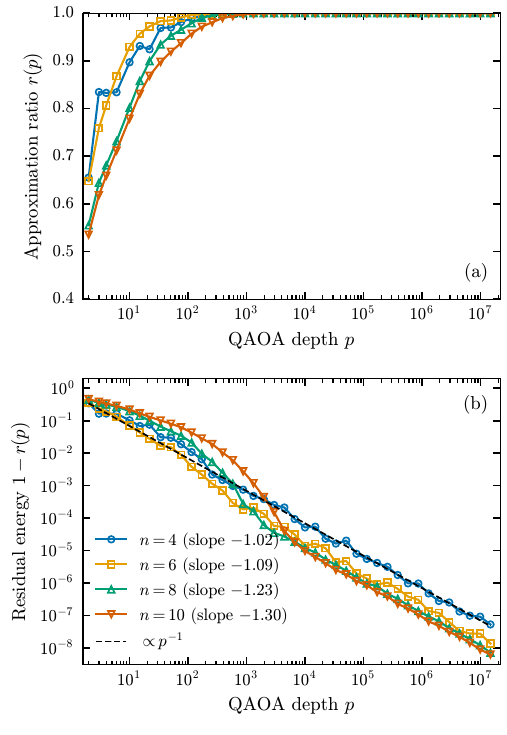}
    \caption{MaxCut CD-QAOA performance on 3-regular graphs of sizes $n \in \{4, 6, 8, 10\}$ up to depth $p = 14,743,109$ (parameters: $T = \sqrt{p}$, 10 random graphs per size, 7 for $n=10$). Top: approximation ratio $R(p)=\langle H_C\rangle/E_{\max}=1-\epsilon_{\mathrm{res}}(p)$ as defined in Section~\ref{sec:scaling} (an energy ratio, not the cut ratio $C/C_{\max}$). Bottom: Residual energy decay consistent with the reference $p^{-1}$ power law over the simulated depths. {}{}}
    \label{fig:maxcut}
\end{figure}

Figure~\ref{fig:maxcut} illustrates the approximation ratio scaling and residual energy decay across several orders of magnitude.

\section{Syndrome Decoding as a Testbed}
\label{sec:decoding}

{}{}

\subsection{Syndrome Decoding as an Optimization Problem}
{}{}
The syndrome decoding problem can be formulated as a combinatorial optimization task \cite{lai_syndrome_2024}. Given a parity-check matrix $H \in \{0,1\}^{r\times n}$ and a syndrome $s \in \{0,1\}^r$, the goal is to find an error vector $e \in \{0,1\}^n$ of minimum Hamming weight such that
\[
e H^T = s.
\]
This problem is NP-complete and serves as a canonical hard optimization problem.

{}{}

Here, the (Hamming) \emph{weight} of a binary vector $e=(e_1,\ldots,e_n)\in\{0,1\}^n$ is the number of its nonzero entries,
\[
\mathrm{wt}(e) = \bigl|\{\ell \in [n] : e_\ell = 1\}\bigr| = \sum_{\ell=1}^{n} e_\ell .
\]
Since each bit of $e$ marks a flipped position, $\mathrm{wt}(e)$ counts the number of errors. Syndrome decoding can then be equivalently written as
\[
\min_{e \in \{0,1\}^n \,:\, eH^T = s} \mathrm{wt}(e),
\]
i.e., searching over all configurations satisfying the syndrome constraint while minimizing weight.

To cast this into a QAOA-compatible form, one defines a cost Hamiltonian whose maximum eigenvalue corresponds to valid low-weight errors. In the check-based formulation, this takes the form \cite{lai_syndrome_2024}
\[
\hat{C}
= \eta \sum_{j=1}^r (-1)^{s_j}\prod_{\ell=1}^n Z_\ell^{H_{j\ell}}
+ \alpha \sum_{\ell=1}^n Z_\ell,
\]
where the first term enforces parity-check constraints, and the second term penalizes large Hamming weight. Here, $\eta$ and $\alpha$ are positive constants which act as weights for the constraint and penalty terms respectively. In the notation of Sections~\ref{sec:prelims} and~\ref{sec:scaling}, the cost Hamiltonian is $H_C=\hat C$.

{}{}

\subsection{Simulation Setup and Block Error Rate (BLER)}

{}{}
To evaluate the baseline decoding capability of the proposed CD-QAOA decoder, we consider the classical $[7,4,3]$ Hamming code transmitted over a binary symmetric channel (BSC) with crossover probability $\varepsilon$. The parity-check matrix of the code is
\begin{equation}
H=
\begin{pmatrix}
1 & 1 & 0 & 1 & 1 & 0 & 0 \\
1 & 0 & 1 & 1 & 0 & 1 & 0 \\
0 & 1 & 1 & 1 & 0 & 0 & 1
\end{pmatrix}.
\end{equation}

For a syndrome $s$, the CD-QAOA decoder applies the midpoint schedule of Theorem~\ref{thm:main_scaling}(b) with $T=\sqrt{p}$ to $\hat C$ with $\eta=4$ and $\alpha=1$, and outputs the most probable computational-basis state $\hat e(s)$ of the final state. A decoding failure occurs when $\hat e(eH^T)\neq e$ for the transmitted error pattern $e$. Since the decoder is a deterministic function of the syndrome and there are only $2^7$ error patterns, the block error rate (BLER) is computed exactly:
\begin{equation*}
\mathrm{BLER}=\sum_{e\in\{0,1\}^7} \varepsilon^{\mathrm{wt}(e)}\,(1-\varepsilon)^{7-\mathrm{wt}(e)}\,\mathbf{1}\bigl[\hat e(eH^T)\neq e\bigr].
\end{equation*}

{}{}We compare the CD-QAOA decoder against the conventional bounded-distance decoder (BDD) {}{} for the $[7,4,3]$ Hamming code, which performs maximum-likelihood decoding for all error patterns within the code's correction capability $t=\lfloor(d-1)/2\rfloor=1$.

\begin{figure}[htbp]
    \centering
    \includegraphics[width=\linewidth]{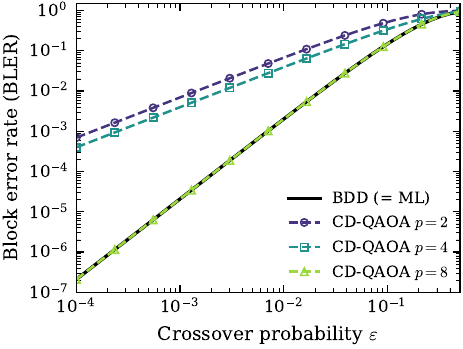}
    \caption{Exact block error rate of the CD-QAOA decoder for the $[7,4,3]$ Hamming code over a BSC, as a function of crossover probability $\varepsilon$ ($T=\sqrt{p}$, $\eta=4$, $\alpha=1$). The solid line is BDD, which coincides with ML decoding for this code. At $p=8$ the CD-QAOA curve coincides with BDD. {}{}}
    \label{fig:bler}
\end{figure}

Figure~\ref{fig:bler} shows that the decoding performance improves with depth. At $p=2$ and $p=4$, the decoder returns the minimum-weight error for only $1$ and $4$ of the $8$ syndromes, respectively, so some single-bit errors are decoded incorrectly and the BLER scales linearly in $\varepsilon$ at small $\varepsilon$. At $p=8$, the decoder returns the minimum-weight error for all $8$ syndromes, so its BLER coincides with that of BDD, and hence of ML decoding, at every crossover probability. For this code BDD is a simple table lookup, so this comparison concerns decoding accuracy rather than computational cost: a zero-training CD-QAOA circuit of modest depth attains optimal decoding performance.{}{}

\subsection{Residual Energy versus Circuit Depth}{}{}

\begin{figure}[htbp]
    \centering
        \includegraphics[width=\linewidth]{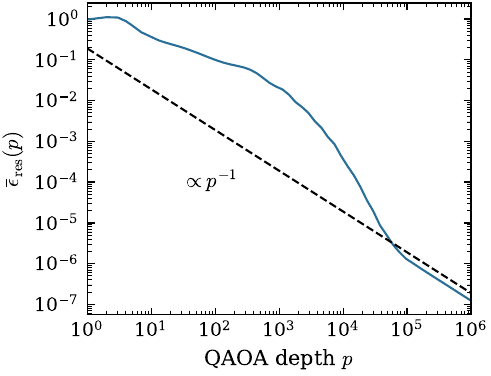}
    \caption{CD-QAOA residual energy for the $[7,4,3]$ Hamming code, averaged over syndromes with their probabilities on a binary symmetric channel with crossover probability $0.1$ ($\eta=4$, $\alpha=1$, midpoint schedule, $T=\sqrt{p}$), up to depth $p=10^{6}$, on a log--log scale. The dashed line shows the reference scaling $p^{-1}$; a fit over $p\geq10^{5}$ gives an exponent of $-1.01$.}
    \label{scaling}
\end{figure}

To investigate the large-depth performance {}{} of the decoder, we study the dependence of the residual energy on the QAOA depth $p$. For each syndrome of the $[7,4,3]$ Hamming code we compute the residual energy $\epsilon_{\mathrm{res}}(p)$ of Eq.~\eqref{def:e_res} for $\hat C$ with $\eta=4$, $\alpha=1$, using the midpoint schedule with $T=\sqrt{p}$ up to $p=10^{6}$, and average it over syndromes, weighting each syndrome by its probability on a binary symmetric channel with crossover probability $0.1$ (Figure~\ref{scaling}). {}{}{}{}

\begin{figure}[htbp]
    \centering
    \includegraphics[width=\linewidth]{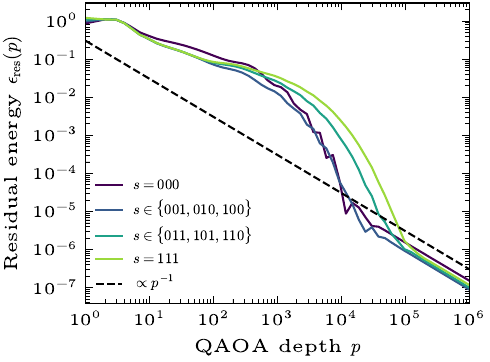}
    \caption{CD-QAOA residual energy $\epsilon_{\mathrm{res}}(p)$ for each of the 8 syndromes of the $[7,4,3]$ Hamming code, simulated separately up to depth $p=10^{6}$ ($\eta=4$, $\alpha=1$, midpoint schedule, $T=\sqrt{p}$). Syndromes of equal weight give identical curves, so 4 distinct curves are visible. Each curve decays slowly at first, then drops steeply over a range of $p$ that ends later for syndromes with smaller spectral gaps, and follows $p^{-1}$ (dashed line) for $p\gtrsim10^{5}$, with fitted exponents between $-1.05$ and $-1.00$.}
    \label{fig:8syndromes}
\end{figure}

To check that the observed decay is not an artifact of averaging, we simulated each of the 8 syndromes of the $[7,4,3]$ code separately, with $\eta=4$, $\alpha=1$ and the midpoint schedule with $T=\sqrt{p}$, up to $p=10^6$ (Figure~\ref{fig:8syndromes}). {}{}. Syndromes of equal weight give identical curves, so the figure shows four distinct curves. For $p\lesssim 10^3$ the decay is slower than $p^{-1}$, and between roughly $10^3$ and $10^5$ it is much faster, ending later for syndromes with smaller spectral gaps. For $p\gtrsim 10^5$ every syndrome follows $p^{-1}$: least-squares fits over $p\ge 10^5$ give exponents between $-1.05$ and $-1.00$. These finite-depth results are consistent with, but do not prove, the asymptotic bound.

\subsection{Extended and Dual Hamming Codes}

To evaluate scaling stability across varying code parameters and parity-check densities, CD-QAOA was further evaluated on the $[7,3,4]$ Hamming dual code and the $[8,4,4]$ extended Hamming code ($\eta = 4$, $\alpha = 1$).

\begin{figure}[htbp]
    \centering
    \includegraphics[width=\linewidth]{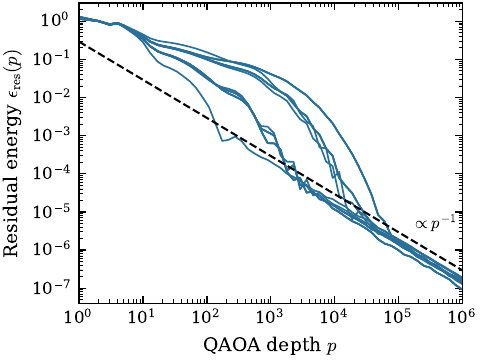}
    \caption{CD-QAOA residual energy $\epsilon_{\mathrm{res}}(p)$ for the $[7,3,4]$ Hamming dual code, with each of the 16 syndromes simulated separately up to depth $p = 10^{6}$ ($\eta = 4$, $\alpha = 1$, midpoint schedule, $T = \sqrt{p}$). Syndromes related by symmetry give identical curves, so 8 distinct curves are visible. Each curve decays slowly at first, then drops steeply over a range of $p$ that comes earlier for syndromes with a larger spectral gap, and finally follows $p^{-1}$ for $p \gtrsim 10^{5}$ (dashed line; fitted exponents between $-1.03$ and $-1.00$). {} {}{}}
    \label{fig:dual_hamming}
\end{figure}

\begin{figure}[htbp]
    \centering
    \includegraphics[width=\linewidth]{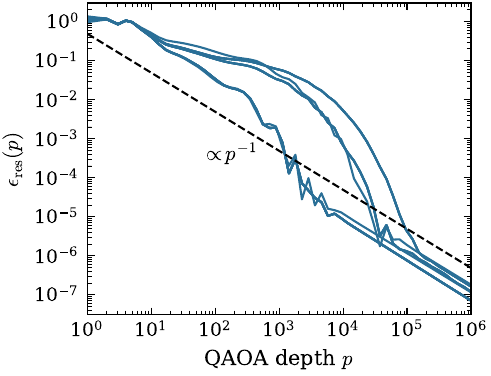}
    \caption{CD-QAOA residual energy $\epsilon_{\mathrm{res}}(p)$ for the $[8,4,4]$ extended Hamming code, with each of the 16 syndromes simulated up to depth $p=10^{6}$ ($\eta=4$, $\alpha=1$, midpoint schedule, $T=\sqrt{p}$). Syndromes related by a symmetry of the code give identical curves, so 5 distinct curves are visible. Each curve decays slowly at first, then drops steeply over a range of $p$ that comes earlier for syndromes with a larger spectral gap, and finally follows $p^{-1}$ (dashed line; fitted exponents over $p\geq 3\times10^{5}$ between $-1.09$ and $-1.00$).}
    \label{fig:extended_hamming}
\end{figure}

Figures~\ref{fig:dual_hamming} and~\ref{fig:extended_hamming} show all 16 syndromes ($2^4=16$) of each code, each simulated separately up to depth $p=10^{6}$ with the midpoint schedule and $T=\sqrt{p}$. With $\eta=4$, $\alpha=1$ the maximizers of $\hat C$ are exactly the minimum-weight errors for every syndrome of both codes; some syndromes have several minimum-weight errors, which is unavoidable for codes of minimum distance 4. In both codes every syndrome follows the same three stages as for the $[7,4,3]$ code and settles onto $p^{-1}$ for $p\gtrsim 2\times10^{5}$ (fitted exponents between $-1.09$ and $-1.00$).

\subsection{Quantum Stabilizer Codes: Check-Based vs. Generator-Based}

We next test CD-QAOA-based decoding to more general quantum stabilizer codes {}{}. We evaluate both check-based ($2n$ physical qubits mapping syndrome parity checks) and generator-based ($n+k$ qubits, one per generator of the normalizer: $n-k$ stabilizers and $2k$ logical operators) decoders applied to the $[[5,1,3]]$ five-qubit code and the $[[7,1,3]]$ Steane code. In the check-based decoder a Pauli error is written in binary symplectic form $e=(x|z)$ on $2n$ qubits, and
\[
\begin{aligned}
\hat C(s)&=\eta\sum_{j}(-1)^{s_j}\prod_{i=1}^{2n}Z_i^{(\Lambda h_j)_i}\\
&\quad+\alpha\sum_{i=1}^{n}W_i,\\
W_i&=\tfrac12\bigl(Z_iZ_{n+i}+Z_i+Z_{n+i}-1\bigr).
\end{aligned}
\]
where $h_j=(h_x|h_z)$ is the $j$-th stabilizer and $\Lambda h_j=(h_z|h_x)$, so that the $j$-th check is satisfied iff the symplectic product $\langle e,h_j\rangle$ equals $s_j$, and $W_i=+1$ if qubit $i$ is error-free and $-1$ otherwise. In the generator-based decoder, basis state $|b\rangle$ of the $n+k$ decoder qubits represents the error $e(b)=z(s)+\sum_i b_i g_i$, where $z(s)$ is a fixed error with syndrome $s$ and the $g_i$ are the stabilizers and logical operators, and $\hat C(s)|b\rangle=\bigl(n-2\,\mathrm{wt}(e(b))\bigr)|b\rangle$.

\begin{figure}[htbp]
    \centering
    \includegraphics[width=\linewidth]{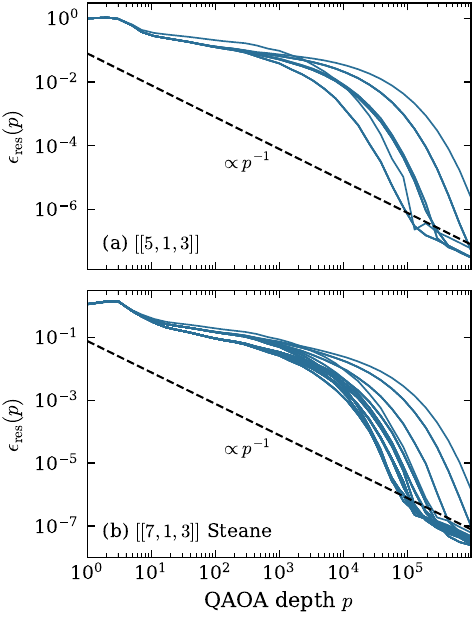} \\
    \vspace{0.2cm}
    \caption{Check-based CD-QAOA residual energy $\epsilon_{\mathrm{res}}(p)$ for every syndrome of (a) the $[[5,1,3]]$ code (16 syndromes) and (b) the $[[7,1,3]]$ Steane code (64 syndromes), up to depth $p\approx 10^{6}$ ($\eta=4$, $\alpha=1$, midpoint schedule, $T=\sqrt{p}$). Syndromes related by a symmetry of the code give identical curves, so 6 and 13 distinct curves are visible. Each curve decays slowly at first, then drops steeply, and then follows $p^{-1}$ (dashed line); by $p\approx 10^{6}$ this holds for 11 of 16 and 57 of 64 syndromes (fitted exponents over $p\geq 3\times10^{5}$ between $-1.06$ and $-0.81$), while the slowest syndromes are still in their steep drop.{}{}}
    \label{fig:quantum_check}
\end{figure}

\begin{figure}[htbp]
    \centering
    \includegraphics[width=\linewidth]{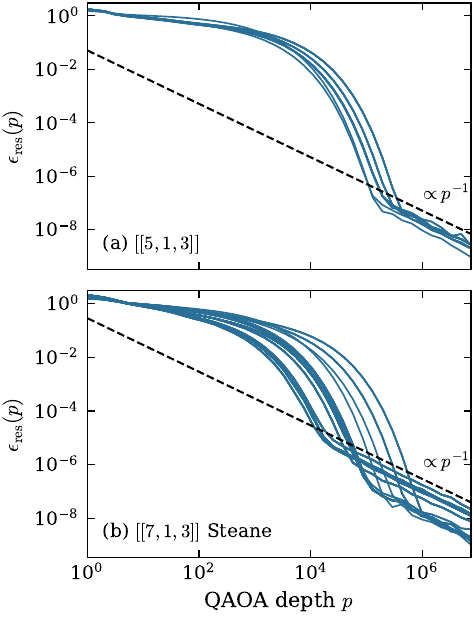} \\
    \caption{Generator-based CD-QAOA residual energy $\epsilon_{\mathrm{res}}(p)$ for every syndrome of (a) the $[[5,1,3]]$ code (16 syndromes) and (b) the $[[7,1,3]]$ Steane code (64 syndromes), up to depth $p \approx 7.4\times 10^{6}$ (midpoint schedule, $T=\sqrt{p}$). Syndromes related by a symmetry of the code give identical curves, so 6 and 13 distinct curves are visible. After a steep drop between $p\approx 10^{4}$ and $3\times 10^{5}$, every curve follows $p^{-1}$ (dashed line; fitted exponents over $p\geq 10^{6}$ between $-1.19$ and $-0.85$).{}{}}
    \label{fig:quantum_generator}
\end{figure}

Both decoders were simulated for every syndrome with the midpoint schedule and $T=\sqrt{p}$: the check-based decoder with $\eta=4$, $\alpha=1$ up to $p\approx 10^{6}$ (Figure~\ref{fig:quantum_check}), and the generator-based decoder, which has no weights to choose, up to $p\approx 7.4\times10^{6}$ (Figure~\ref{fig:quantum_generator}). With $\eta=4$, $\alpha=1$ the maximizers of the check-based Hamiltonian are exactly the minimum-weight errors for every syndrome, as for the classical codes; for $\alpha>\eta$ a violated check costs less than an additional error, and the maximizer need not be consistent with the syndrome. In both formulations the residual energy shows the same three stages as for the classical codes: a slow decay, a steep drop, then $p^{-1}$. For the generator-based decoder all 80 syndromes reach the $p^{-1}$ regime (fitted exponents over $p\geq 10^{6}$ between $-1.19$ and $-0.85$). For the check-based decoder this holds by $p\approx 10^{6}$ for 11 of 16 and 57 of 64 syndromes (fitted exponents over $p\geq 3\times10^{5}$ between $-1.06$ and $-0.81$); the remaining syndromes are still in their steep drop, decaying faster than $p^{-1}$. The code for all the experiments is available publicly \cite{biswas_cd_qaoa_codebase_2026} {}{}{}

\section{Comparison of Parameter Schedules: CD-Inspired, TQA and Variational}
\label{sec:benchmarks}
{}{}

The previous section compared the output of the CD-QAOA decoder with BDD. Here we instead compare different ways of choosing the QAOA angles: the prescribed CD-inspired schedule, the prescribed Trotterized Quantum Annealing (TQA) schedule~\cite{sack_quantum_2021}, and variationally optimized angles. We measure the residual energy as a function of depth and of classical compute time, on syndrome decoding, MaxCut, a narrow-gap Ising chain and five NP-hard problems. As discussed in the introduction, the midpoint schedule has a residual-energy upper bound $O(p^{-1})$ under the stated assumptions, whereas fixed-step TQA can show increasing or oscillatory errors at larger tested depths. These experiments illustrate practical trade-offs; finite-depth data do not prove an asymptotic bound. {}{}

\subsection{Syndrome Decoding: CD-Inspired vs Gradient-Based Optimization}

\begin{figure}[htbp]
    \centering
    \includegraphics[width=\linewidth]{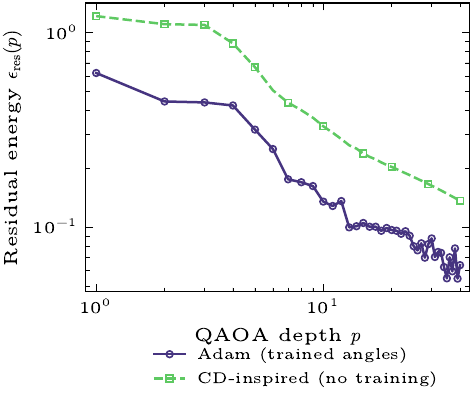}
    \caption{CD-inspired schedule ($T=\sqrt{p}$, no training) vs Gradient-based optimization (Adam, 100 steps from the TQA ramp) for Syndrome~7 of the $[7,4,3]$ code with $\eta=4$, $\alpha=1$, $p = 1$ to $40$. {}{}}
    \label{fig:cd_vs_adam_synd7}
\end{figure}

{}{} {}{} We first compare the CD-inspired schedule with variationally optimized angles for syndrome~7 ($s=111$) of the $[7,4,3]$ Hamming code, for depths $p=1$ to $40$. At each depth, all $2p$ angles are optimized independently by gradient ascent on $\langle H_C\rangle$ (gradient-based optimization), using the momentum-based Adam variant~\cite{kingma_adam_2015}, with exact gradients of a noiseless state-vector simulation, computed by the adjoint method in NumPy. The angles are initialized on the TQA ramp $\gamma_k=\Delta t\,(k-\tfrac12)/p$, $\beta_k=\Delta t\,\bigl(1-(k-\tfrac12)/p\bigr)$ with $\Delta t=0.5$, and we run $100$ Adam steps with learning rate $0.02$ (other hyperparameters at their defaults, $\beta_1=0.9$, $\beta_2=0.999$), reporting the best energy reached. Both methods use the weights $\eta=4$, $\alpha=1$ of Section~\ref{sec:decoding}, and the CD-inspired curve uses the midpoint schedule of Theorem~\ref{thm:main_scaling}(b), $\lambda_k=(k-\tfrac12)/p$, with $T=\sqrt{p}$. At these weights $100$ Adam steps do not converge: Adam's error stays above $5\times10^{-2}$ up to $p=40$, a factor $1.8$--$2.7$ below the CD-inspired schedule at the same depth (Fig.~\ref{fig:cd_vs_adam_synd7}).

\begin{figure}[htbp]
    \centering
    \includegraphics[width=\linewidth]{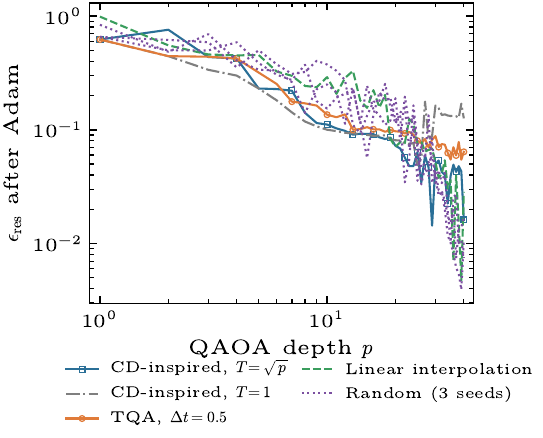}
    \caption{Residual energy reached by Adam ($100$ steps, learning rate $0.02$) at each depth $p = 1$ to $40$ on Syndrome~7 of the $[7,4,3]$ code ($\eta=4$, $\alpha=1$), for seven initializations: CD-inspired with $T=\sqrt{p}$ (blue, squares) and with $T=1$ (grey, dash-dotted), TQA with $\Delta t=0.5$ (orange, circles), linear interpolation (green, dashed) and three random initializations (purple, dotted; seeds 42, 100, 777).}
    \label{fig:init_comparison}
\end{figure}

\paragraph{Key insights.}
\begin{enumerate}
    \item \textbf{Runtime efficiency:} Training the angles with Adam at every depth up to $p = 40$ took $12.7$ seconds of CPU time in total (the single-threaded benchmark of Fig.~\ref{fig:time_synd7}) and reached a final error of $6.4 \times 10^{-2}$ (best over $p \le 40$: $5.5 \times 10^{-2}$).
    \item \textbf{Depth superiority:} In the same $12.7$-second budget, evaluating the CD-inspired schedule without training at every depth of the benchmark grid ($p = 1, \dots, 40$, then $\times 1.15$ per step) reached depth $p = 30{,}085$ with an error of $1.4 \times 10^{-4}$ --- roughly $460\times$ lower.
    \item \textbf{Initialization sensitivity:} The result Adam reaches depends on how its initial parameters are seeded (Fig.~\ref{fig:init_comparison}): with a fixed budget of $100$ steps, ramp initializations do best up to $p\approx20$, while random and linear starts give the lowest errors at $p=30$--$40$. The CD-inspired schedule has no such dependence: its angles are fixed by the schedule rather than optimized, and its only free parameter is the runtime constant $c$ in $T=c\sqrt{p}$. By Theorem~\ref{thm:main_scaling}(b), the $O(p^{-1})$ bound holds for every fixed $c>0$; the choice of $c$ affects only the prefactor. {}{}
\end{enumerate}

\paragraph{Initialization strategies.}
We compare the following parameter initialization schemes:
\begin{itemize}
    \item \textbf{CD-Inspired ($T_{\mathrm{opt}} \propto \sqrt{p}$):} Derived from counterdiabatic driving principles, with optimal total annealing time $T_{\mathrm{opt}} \propto \sqrt{p}$ and discrete step $\tau_{\mathrm{opt}} = T_{\mathrm{opt}}/p \propto 1/\sqrt{p}$. For layer $k \in \{1, \dots, p\}$, $\gamma_k = (\sqrt{p}/p)\,\lambda_k$ and $\beta_k = (\sqrt{p}/p)(1 - \lambda_k)$ with $\lambda_k = (k-\tfrac12)/p$. Both CD-Inspired and TQA share the same linear ramp shape, but TQA uses a fixed maximum rotation angle independent of $p$, whereas CD-Inspired shrinks the maximum angle as $1/\sqrt{p}$.
    \item \textbf{CD-Inspired (constant $T = 1$):} Holds the total continuous time fixed at $T = 1$ regardless of $p$, forcing $\tau$ to shrink as $1/p$. Because the adiabatic error is frozen at a large constant ($T = 1$ is effectively a fast quench), this schedule hits a hard performance plateau, validating the necessity of the $T_{\mathrm{opt}}$ scaling law.
    \item \textbf{TQA (Trotterized Quantum Annealing):} Motivated by discretizing continuous adiabatic quantum computing with a fixed effective time step $\Delta t = 0.5$, this gives $\gamma_k \approx \Delta t \cdot \lambda(t_k)$ and $\beta_k \approx \Delta t \cdot (1 - \lambda(t_k))$. The total simulated annealing time $T$ grows linearly with depth ($T = p \Delta t \propto p$).
    \item \textbf{Linear interpolation:} A na\"ive heuristic with $\gamma_k = 2\pi [0.1 + 0.8(k-1)/(p-1)]$ and $\beta_k = 2\pi [0.9 - 0.8(k-1)/(p-1)]$. After training it is worse than the ramp initializations up to $p \approx 20$, but among the best at $p = 30$--$40$ (median error $3.6 \times 10^{-2}$, best $4.7 \times 10^{-3}$).
    \item \textbf{Random initializations:} $\gamma_k, \beta_k \sim \mathcal{U}(0, 2\pi)$. Worse than the ramp initializations at small depth, but at $p = 30$--$40$ they give the lowest errors of all seven strategies (medians $1.1$--$2.6 \times 10^{-2}$, best $3.9 \times 10^{-3}$). With $\eta = 4$, no initialization converges within $100$ Adam steps; among the ramp initializations the CD-inspired one ($T=\sqrt{p}$) gives the lowest error at every depth from $p = 20$ to $40$ except $p = 25$ (median $4.3\times10^{-2}$ over $p = 30$--$40$, against $7.0\times10^{-2}$ for TQA).
\end{itemize}

\subsection{Computation Time Benchmarking}

To compare the methods at equal classical cost, each method was given the same budget of 900\,s (15 min) of CPU time, measured as process time on a single thread with the same state-vector simulator for every method. The budget is cumulative over depths, not a limit per circuit evaluation. A method runs depth by depth and stops after the first depth at which the cumulative time exceeds 900\,s, so its last point can lie beyond the budget.

\begin{figure}[htbp]
    \centering
    \includegraphics[width=\linewidth]{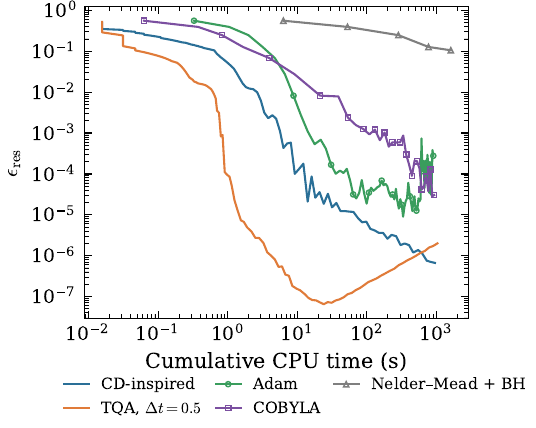}
    \caption{Residual energy $\epsilon_{\mathrm{res}}$ versus cumulative CPU time for MaxCut on a 3-regular graph with $n=8$ vertices ($H_C=-\sum_{(i,j)\in E}Z_iZ_j$). Each method has a budget of 900\,s. Optimizer curves are sparse because each depth requires a full optimization. The last point of the basin-hopping curve lies beyond 900\,s (about 1610\,s).}
    \label{fig:time_maxcut}
\end{figure}

\begin{figure}[htbp]
    \centering
    \includegraphics[width=\linewidth]{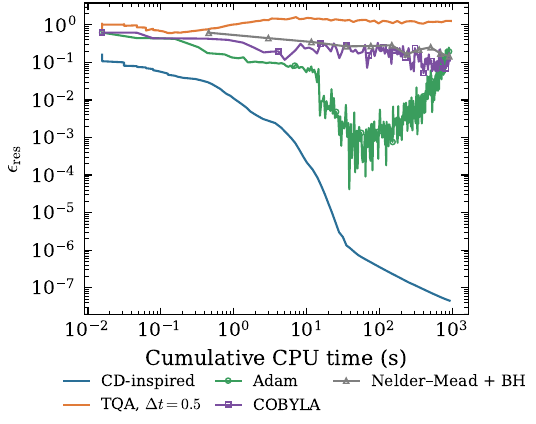}
    \caption{Residual energy $\epsilon_{\mathrm{res}}$ versus cumulative CPU time for syndrome $s=111$ of the $[7,4,3]$ Hamming code ($\eta=4$, $\alpha=1$, $n=7$). Each method has a budget of 900\,s. The CD-inspired and TQA curves run to depths up to $p\approx3\times10^{6}$. Optimizer curves are sparse because each depth requires a full optimization. The last point of a curve can lie beyond 900\,s.}
    \label{fig:time_synd7}
\end{figure}

The same budget applies to the prescribed schedules. The CD-inspired and TQA schedules need one circuit evaluation per depth and no parameter search, so they spend the budget on depth: on syndrome~7 the CD-inspired sweep reaches $p=3{,}029{,}173$, and on MaxCut ($n=8$) it reaches $p=139{,}953$. The optimizers spend the budget on parameter search at each depth. Adam~\cite{kingma_adam_2015}, implemented in NumPy with exact adjoint gradients as in the previous subsection, reaches at most $p=338$; COBYLA~\cite{powell1994cobyla} reaches at most $p=114$; and basin-hopping~\cite{wales1997basinhopping} with the Nelder--Mead simplex method~\cite{nelder1965simplex} as its local minimizer reaches at most $p=11$ on syndrome~7. {}{}. The horizontal axis of Figs.~\ref{fig:time_synd7} and~\ref{fig:time_maxcut} is this cumulative CPU time, not the time per circuit evaluation. Each point corresponds to one depth, so the optimizer curves are sparse. {}{}

On syndrome~7, the CD-inspired schedule reaches $\epsilon_{\mathrm{res}}=1.1\times10^{-2}$ after 1\,s, $2.2\times10^{-4}$ after 10\,s, $3.1\times10^{-7}$ after about 112\,s, and $4.5\times10^{-8}$ at the end of the budget. Adam reaches its best value, $4.2\times10^{-5}$, at $p=70$ (38\,s), and its error then increases with depth. This is likely because 100 Adam steps at learning rate $0.02$ are too few to optimize more than about 150 angles. COBYLA and Nelder--Mead with basin hopping stay above $5\times10^{-2}$ and $10^{-1}$ respectively. Fixed-step TQA with $\Delta t=0.5$ does not converge on this instance: $\epsilon_{\mathrm{res}}$ stays between $0.60$ and $1.60$ at every depth. With $\eta=4$ the cost Hamiltonian is larger than with $\eta=\alpha=1$ ($E_{\max}=17$ instead of $8$), and we did not retune $\Delta t$ for it.

On MaxCut ($n=8$), the picture differs. TQA reaches its best error, $6.5\times10^{-8}$, at $p=3700$, lower than any error the CD-inspired schedule reaches within the budget. TQA's error then rises with depth, and from about 600\,s on the CD-inspired error is the lower of the two: at the end of the budget it is $6.7\times10^{-7}$, against $2.0\times10^{-6}$ for TQA. Neither schedule is uniformly better on this instance. The basin-hopping run on MaxCut ends at 1610\,s, because its fifth depth took about 840\,s.

These comparisons use one problem instance per figure, fixed optimizer settings that were not tuned, and one machine. They show what a fixed compute budget buys for each method and do not establish a general ranking. 

{}{}

\subsection{Zero-Training Scaling: CD vs TQA}

\begin{figure}[htbp]
    \centering
    \includegraphics[width=\linewidth]{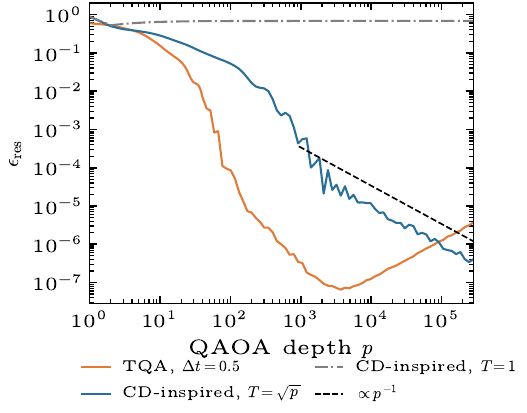}
    \caption{Zero-training residual energy vs depth for MaxCut on the 3-regular graph with $n = 8$ of Fig.~\ref{fig:time_maxcut}: TQA with $\Delta t = 0.5$ (orange), CD-Inspired with $T=\sqrt{p}$ (blue) and with $T=1$ (grey, dash-dotted), all on the midpoint ramp; dashed: $\propto p^{-1}$.}
    \label{fig:zerotraining_maxcut}
\end{figure}

\begin{figure}[htbp]
    \centering
    \includegraphics[width=\linewidth]{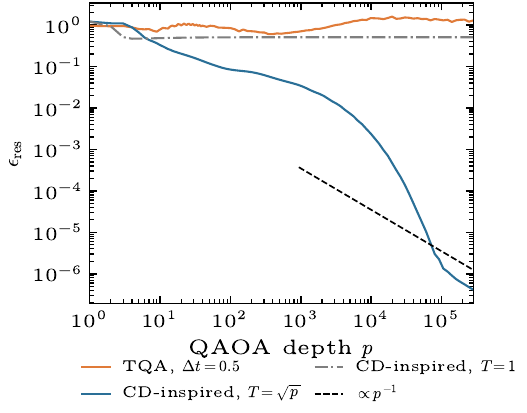}
    \caption{Zero-training residual energy vs depth for Syndrome~7 of the $[7,4,3]$ code ($\eta=4$, $\alpha=1$): TQA with $\Delta t = 0.5$ (orange), CD-Inspired with $T=\sqrt{p}$ (blue) and with $T=1$ (grey, dash-dotted), all on the midpoint ramp; dashed: $\propto p^{-1}$.}
    \label{fig:zerotraining_synd7}
\end{figure}

We compare the pure zero-training scaling of TQA ($T \propto p$, fixed step $\Delta t = 0.5$) against CD-Inspired ($T = \sqrt{p}$, midpoint schedule) on both the MaxCut ($n=8$, the graph of Fig.~\ref{fig:time_maxcut}) and Syndrome~7 ($\eta=4$, $\alpha=1$) problems, up to $p = 281{,}491$; a CD-inspired schedule with constant $T = 1$ is shown for reference. On MaxCut (Fig.~\ref{fig:zerotraining_maxcut}), TQA is the more accurate schedule at moderate depth: its error falls to $6.5\times10^{-8}$ at $p = 3700$, but then grows proportionally to $p$, and the CD-inspired schedule, which keeps decreasing (fitted exponent $-0.98$ for $p \ge 10^4$), is more accurate beyond $p \approx 9\times10^{4}$ ($4.0\times10^{-7}$ against $3.6\times10^{-6}$ at the largest depth). On Syndrome~7 (Fig.~\ref{fig:zerotraining_synd7}), TQA with $\Delta t = 0.5$ does not converge (error between $0.6$ and $1.6$ at every depth, cf.\ Section~\ref{sec:gap_analysis}), whereas the CD-inspired schedule is more accurate at every depth $p \ge 5$ and reaches $4.1\times10^{-7}$. With constant $T = 1$ the error saturates ($0.68$ and $0.51$), as expected for a fixed total evolution time.

\subsection{TQA and CD-Inspired QAOA for Problems with Narrow Gaps}

To investigate how the spectral gap affects performance, we constructed a $6$-qubit transverse field Ising chain ($J = 3.4$, $h_z = 0.005$) tuned to have an avoided crossing with $\Delta_{\min} = 0.0231$.

\begin{figure}[htbp]
    \centering
    \includegraphics[width=\linewidth]{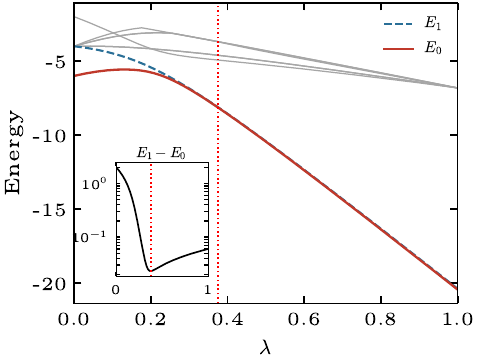}
    \caption{Instantaneous energy spectrum of the 6-qubit transverse-field Ising chain $H(\lambda)=(1-\lambda)H_S+\lambda H_T$, with $H_S=-h_x\sum_i X_i$, $H_T=-J\sum_i Z_iZ_{i+1}-h_z\sum_i Z_i$ (periodic), $J=3.4$, $h_x=1$, $h_z=0.005$. The curves are the lowest eigenvalues of $H(\lambda)$. As for the two-qubit Ising model (Section~\ref{sec:canonical}, Appendix~\ref{app:spectra}), this chain is minimized, so the relevant levels are the lowest ones. The dotted red line marks $\lambda^*\approx0.374$, where the gap $E_1-E_0$ is smallest ($\Delta_{\min}=0.0231$). This is an avoided crossing: $E_0$ and $E_1$ approach each other there but never cross, because the transverse field couples them. The gap is $2.0$ at $\lambda=0$ and $0.060$ at $\lambda=1$. The minimum is taken over a 1000-point grid in $\lambda$; a continuous minimization gives the same value to four digits. {}{}}
    \label{fig:ising_spectrum}
\end{figure}

\begin{figure}[htbp]
    \centering
    \includegraphics[width=\linewidth]{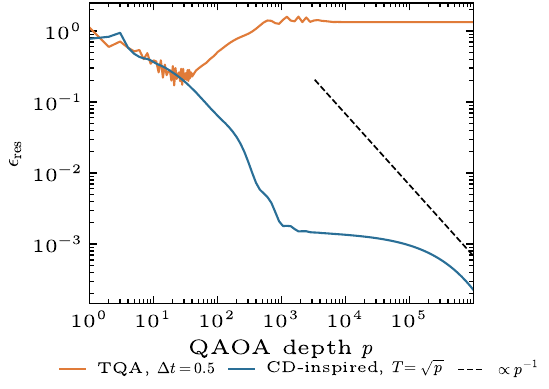}
    \caption{Zero-training residual energy $(\langle H_T\rangle - E_{\min})/|E_{\min}|$ vs depth on the narrow-gap Ising chain of Fig.~\ref{fig:ising_spectrum}: TQA with $\Delta t = 0.5$ (orange) and CD-Inspired with $T=\sqrt{p}$ (blue), both on the midpoint ramp; dashed: $\propto p^{-1}$ through the last point.}
    \label{fig:ising_error}
\end{figure}

Here, we compare how TQA and the CD-Inspired schedule navigate this narrow avoided crossing (Fig.~\ref{fig:ising_error}). TQA with $\Delta t = 0.5$ does not converge: its error is smallest ($0.17$) at $p = 21$ and saturates near $1.3$ from $p \approx 10^3$. The CD-inspired error falls to $1.8\times10^{-3}$ at $p \approx 10^3$ and then stays on a slowly decreasing plateau up to $p \approx 10^5$; its height, about half of $(E_1-E_0)/|E_{\min}|$ at $\lambda = 1$, corresponds to roughly half of the population being left in the first excited state at the crossing. Only once $T = \sqrt{p}$ becomes comparable to $1/\Delta_{\min}^2 \approx 1.9\times10^3$ does the error fall again ($2.3\times10^{-4}$ at $p \approx 10^6$), with a local exponent just reaching $-1$: narrow gaps delay the onset of the $p^{-1}$ regime, consistent with the gap dependence of the constant in Theorem~\ref{thm:main_scaling}.

\paragraph{Gap scan.}
To further explore this relationship, we scanned the Ising parameter space to find $10$ systems with minimum spectral gaps ranging logarithmically from $\sim 0.005$ to $0.5$:
\begin{figure}[htbp]
    \centering
    \includegraphics[width=\linewidth]{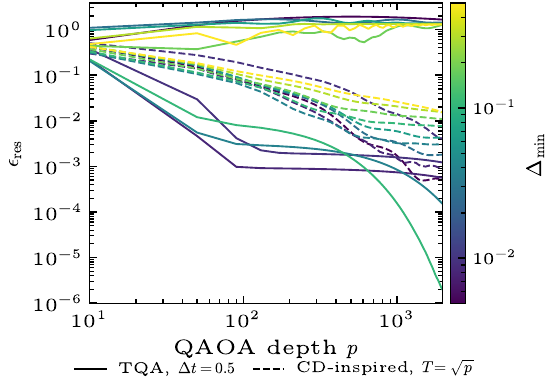}
    \caption{TQA with $\Delta t = 0.5$ (solid) vs CD-Inspired with $T=\sqrt{p}$ (dashed, midpoint schedule) across $10$ Ising chains with minimum gaps $\Delta_{\min}$ from $0.005$ to $0.5$ (colour), $p = 10$ to $1970$. TQA converges only for the four chains with $J \le 2.62$; for the six with $J \ge 3.44$ its error stays near $1.3$, whatever the gap. The CD-inspired error decreases for every chain ($5\times10^{-4}$ to $1.6\times10^{-2}$ at $p = 1970$).}
    \label{fig:ising_gap_scan}
\end{figure}

\subsection{Spectral Gap Analysis Across Syndromes}
\label{sec:gap_analysis}

We computed the minimum spectral gap $\Delta=\min_{\lambda\in[0,1]}\bigl(E_{\max}(\lambda)-E_2(\lambda)\bigr)$ for all $2^3=8$ syndromes of the $[7,4,3]$ Hamming code, with $\eta=4$, $\alpha=1$ and the maximization convention of Section~\ref{sec:scaling}. Every syndrome has a unique maximizer, and syndromes of equal weight have equal gaps.

\begin{table}[htbp]
\centering
\resizebox{\columnwidth}{!}{\begin{tabular}{cccc}
\hline
Syndrome & Bits & Min gap $\Delta$ & $\lambda$ at minimum \\
\hline
0 & $[0\,0\,0]$ & \textbf{0.8712} & 0.256 \\
1 & $[0\,0\,1]$ & 0.6148 & 0.329 \\
2 & $[0\,1\,0]$ & 0.6148 & 0.329 \\
3 & $[0\,1\,1]$ & 0.5049 & 0.331 \\
4 & $[1\,0\,0]$ & 0.6148 & 0.329 \\
5 & $[1\,0\,1]$ & 0.5049 & 0.331 \\
6 & $[1\,1\,0]$ & 0.5049 & 0.331 \\
7 & $[1\,1\,1]$ & \textbf{0.4490} & 0.330 \\
\hline
\end{tabular}}
\caption{Minimum gap between the two largest eigenvalues of $H(\lambda)$ for the 8 syndromes of the $[7,4,3]$ Hamming code ($\eta=4$, $\alpha=1$).}
\label{tab:syndrome_gaps}
\end{table}

Syndrome~7 ($s=111$) has the smallest gap, $\Delta=0.4490$ at $\lambda\approx0.330$, and syndrome~0 (the all-zero, no-error syndrome) the largest, $\Delta=0.8712$ at $\lambda\approx0.256$. We use these two syndromes below.

\paragraph{Fixed-step TQA: an upper bound on its state error. {}}
{}
{}
The CD-inspired schedule of Theorem~\ref{thm:main_scaling}(b) shrinks the step as $\tau=1/\sqrt p$; TQA keeps it fixed at $\Delta t$, so $T=p\Delta t$. Applying the three estimates of the proof of Theorem~\ref{thm:main_scaling}(a) to TQA gives a coarse upper bound on its state error $\epsilon_{\mathrm{state,TQA}}(p)=\|(I-P_0)|\psi_p\rangle\|$:
\begin{align}
\epsilon_{\mathrm{state,TQA}}(p) &\le \underbrace{\frac{\tilde C_A}{\Delta t \cdot p}}_{\to 0} + \underbrace{\frac{\|H_C - H_M\| \cdot \Delta t}{2}}_{\text{coarse path bound}} \nonumber\\
&\quad + \underbrace{\frac{\|[H_M, H_C]\| \cdot \Delta t^2 \cdot p}{12}}_{\to \infty}.
\end{align}
The second term is the path estimate $\|H_C-H_M\|T/(2p)$ of Eq.~\eqref{eq:epsD} with $T=p\Delta t$; it is independent of $p$. For the midpoint ramp used by TQA, $\sum_{j=1}^p\lambda_j(1-\lambda_j)=p/6+1/(12p)$; the $p/6$ gives the displayed product-formula coefficient, and the remaining term, $\|[H_M,H_C]\|\Delta t^2/(24p)$, is absorbed into the first term through $\tilde C_A=C_A+\|[H_M,H_C]\|\Delta t^3/24$. For the instances below, $\tilde C_A$ exceeds $C_A$ by $0.30$, which does not change any value in Table~\ref{tab:pstar}. The first bound term decreases as $1/p$ and the third grows linearly. This coarse bound, rather than the actual error, is minimized at the continuous depth
\begin{equation}
\bar p^* = \sqrt{\frac{12 \tilde C_A}{\|[H_M, H_C]\| \cdot \Delta t^3}}
\end{equation}
and grows beyond that. This does not imply divergence or a positive error floor for the actual circuit error. A residual-energy upper bound follows by squaring the state-error bound and multiplying by $(E_{\max}-E_{\min})/|E_{\max}|$, as in Eq.~\eqref{statetores}.

\begin{figure}[htbp]
    \centering
    \includegraphics[width=\linewidth]{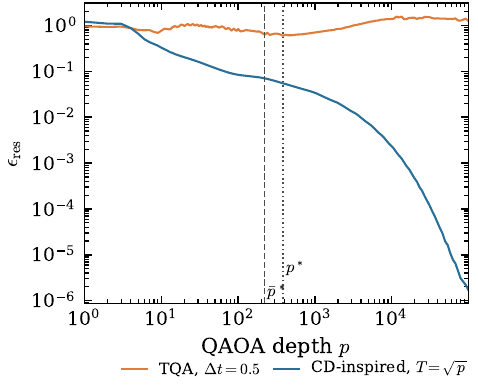}
    \caption{Residual energy versus depth on syndrome~7 ($s=111$, smallest gap; $\eta=4$, $\alpha=1$) for fixed-step TQA ($\Delta t=0.5$) and the CD-inspired schedule ($T=\sqrt p$). Dashed: bound minimizer $\bar p^*=222$; dotted: depth of the smallest TQA error, $p^*=386$. TQA does not converge: $\epsilon_{\mathrm{res}}$ stays between $0.60$ and $1.57$ up to $p=10^5$.}
    \label{fig:tqa_div_synd7}
\end{figure}

\begin{figure}[htbp]
    \centering
    \includegraphics[width=\linewidth]{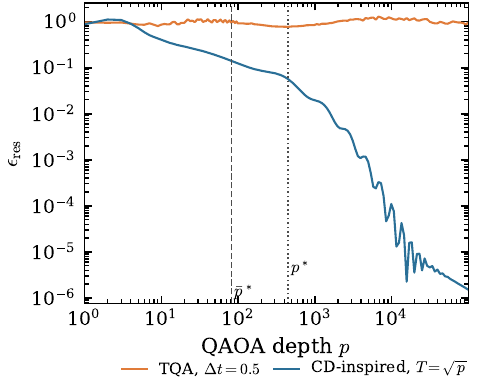}
    \caption{As Fig.~\ref{fig:tqa_div_synd7}, for syndrome~0 ($s=000$, largest gap). Here $\bar p^*=82$ and $p^*=447$; $\epsilon_{\mathrm{res}}$ stays between $0.77$ and $1.28$.}
    \label{fig:tqa_div_synd0}
\end{figure}

\paragraph{Theoretical vs empirical $p^*$.}

\begin{table}[htbp]
\centering
\resizebox{\columnwidth}{!}{\begin{tabular}{lcc}
\hline
Quantity & Syndrome 7 ($\Delta = 0.4490$) & Syndrome 0 ($\Delta = 0.8712$) \\
\hline
$\|H_C - H_M\|$ & 19.51 & 19.51 \\
$\|[H_M, H_C]\|$ & 57.98 & 57.98 \\
$C_A$ & 29{,}641 & 4{,}082 \\
Bound minimizer $\bar p^*$ & 222 & 82 \\
Depth of smallest TQA error $p^*$ & 386 & 447 \\
$\epsilon_{\mathrm{res}}$ at $p^*$ & 0.60 & 0.77 \\
\hline
\end{tabular}}
\caption{Minimizer $\bar p^*$ of the derived coarse {}{} TQA bound versus the depth $p^*$ of the smallest fixed-step TQA error ($\eta=4$, $\alpha=1$, $\Delta t=0.5$).}
\label{tab:pstar}
\end{table}

With $\eta=4$ and $\Delta t=0.5$, fixed-step TQA does not converge on either syndrome: its residual energy stays of order one up to $p=10^5$, so $p^*$ marks only the shallowest point of a flat curve and is not an optimal depth. The bound does not predict this quantitatively: even at $\bar p^*$ it is about $540$ (syndrome~7) and $200$ (syndrome~0), far above the trivial bound $\epsilon_{\mathrm{state}}\le1$, so it is vacuous for these instances. {}{}

\paragraph{Adaptive $\Delta t^*(p)$ schedule.}
Inverting the coarse-bound minimizer relation gives the following candidate adaptive time step:
\begin{equation}
\Delta t^*(p) = \left(\frac{12 C_A}{\|[H_M, H_C]\| \cdot p^2}\right)^{1/3},
\end{equation}
implying $T = p \cdot \Delta t^* \propto p^{1/3}$, which recovers the baseline runtime scaling analyzed in Section~\ref{sec:scaling}. This TQA uses the same midpoint ramp as the CD-inspired schedule, with a different total time, so the bound $\epsilon_{\mathrm{state}}\le\overline C_A/T+B_{\mathrm{CD}}T^3/p^2$ from the proof of Theorem~\ref{thm:main_scaling}(b) applies with $T\propto p^{1/3}$ and gives $\epsilon_{\mathrm{res}}=O(p^{-2/3})$.

\begin{figure}[htbp]
    \centering
    \includegraphics[width=\linewidth]{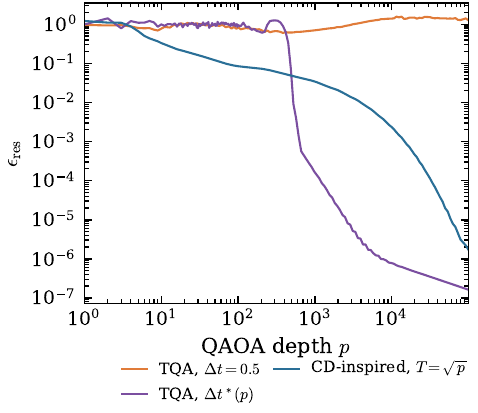}
    \caption{Residual energy versus depth on syndrome~7 ($s=111$; $\eta=4$, $\alpha=1$) for TQA with the adaptive step $\Delta t^*(p)$ ($T\propto p^{1/3}$), fixed-step TQA ($\Delta t=0.5$) and the CD-inspired schedule ($T=\sqrt p$), all on the midpoint ramp.}
    \label{fig:adaptive_synd7}
\end{figure}

\begin{figure}[htbp]
    \centering
    \includegraphics[width=\linewidth]{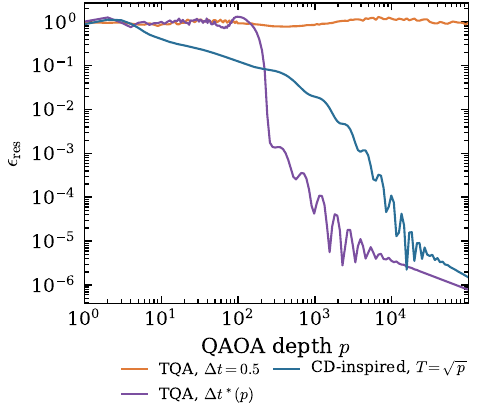}
    \caption{As Fig.~\ref{fig:adaptive_synd7}, for syndrome~0 ($s=000$).}
    \label{fig:adaptive_synd0}
\end{figure}

The adaptive step makes TQA converge. From $p\approx500$ (syndrome~7) and $p\approx220$ (syndrome~0), its error is below the CD-inspired error up to the largest depth simulated, $p\approx10^5$: $1.6\times10^{-7}$ against $1.7\times10^{-6}$, and $7.9\times10^{-7}$ against $1.5\times10^{-6}$. It runs for a longer total time there ($T=849$ and $439$ against $\sqrt p=316$), and its error decays as $p^{-0.67}$ over $p\ge10^4$, consistent with the $O(p^{-2/3})$ bound. If these trends continue, the CD-inspired schedule, whose error approaches $p^{-1}$, overtakes it at larger depths, which we did not simulate.

\paragraph{Asymptotic scaling summary.}

\begin{table}[htbp]
\centering
\resizebox{\columnwidth}{!}{\begin{tabular}{lccc}
\hline
Schedule & $T(p)$ & State error & Asymptotic \\
\hline
CD-Inspired & $T \propto p^{1/2}$ & $O(p^{-1/2})$ & Converges to $0$ \\
TQA (fixed $\Delta t$) & $T \propto p$ & Bound grows & No guarantee here \\ TQA (adaptive $\Delta t^*(p)$) & $T \propto p^{1/3}$ & $O(p^{-1/3})$ & Converges to $0$ \\
Baseline discretisation & $T \propto p^{1/3}$ & $O(p^{-1/3})$ & Converges to $0$ \\
\hline
\end{tabular}}
\caption{State-error guarantees under the assumptions of Section~\ref{sec:scaling}. Fixed-step TQA has no convergence guarantee from the displayed bound.}
\label{tab:schedule_comparison}
\end{table}

\subsection{Real-World Combinatorial Optimization Benchmarks}

To check whether the behaviour seen on the tuned Ising chain also appears in standard problems, we mapped five classic NP-hard optimization problems to QAOA using standard cost-function-to-qubits mappings~\cite{lucas_ising_2014}.

\paragraph{Problem formulations.}
For all problems, the mixer Hamiltonian is taken to be $H_M = -\sum_{i=1}^n X_i$, the initial state is $|+\rangle^{\otimes n}$, and binary variables $x_i \in \{0,1\}$ are encoded by the diagonal operators $\hat x_i = (I - Z_i)/2$, which have eigenvalue $x_i$ on $|x\rangle$.

\begin{enumerate}
    \item \textbf{Number Partitioning:} Partition a set of integers $S = \{a_1, \ldots, a_n\}$ to minimize the subset-sum difference. $H_C = \left(\sum_i a_i Z_i\right)^2 + \zeta \sum_i (i+1) Z_i$, with $\zeta = 0.01$. Minimum gap $\sim 6 \times 10^{-6}$.
    \item \textbf{Weighted MaxCut:} Maximize the total weight of edges crossing a vertex partition. $H_C = -\sum_{(i,j)} \frac{w_{ij}}{2}(1 - Z_i Z_j) - \zeta \sum_i (i+1) Z_i$, on a 7-cycle plus random chords, with signed weights: $|w_{ij}|\sim\mathcal{U}(0.5,3)$ on cycle edges and $\mathcal{U}(0.3,2)$ on chords, negative with probability $0.3$ and $0.4$, respectively. Minimum gap $\sim 1.3 \times 10^{-4}$.
        \item \textbf{Minimum Vertex Cover:} Find the smallest subset of vertices touching every edge. $H_C = A \sum_{(u,v)} (I - \hat x_u)(I - \hat x_v) + B \sum_v \hat x_v$, with $A = 2.0$, $B = 1.0$. Minimum gap $\sim 0.28$.
    \item \textbf{Exact Cover:} Select a sub-collection of sets covering every element exactly once. $H_C = A \sum_j \bigl(I - \sum_{i: j \in S_i} \hat x_i\bigr)^2$, with $A = 4.0$, covering $m = 5$ elements. Minimum gap $\sim 0.40$.
    \item \textbf{Portfolio Optimization:} Select $k$ assets to balance expected return against covariance risk. $H_C = q \sum_{i,j} \Sigma_{ij} \hat x_i \hat x_j - \sum_i \mu_i \hat x_i + A\bigl(\sum_i \hat x_i - k I\bigr)^2$. Minimum gap $\sim 3.4 \times 10^{-4}$.
\end{enumerate}

\begin{figure}[htbp]
    \centering
    \includegraphics[width=\linewidth]{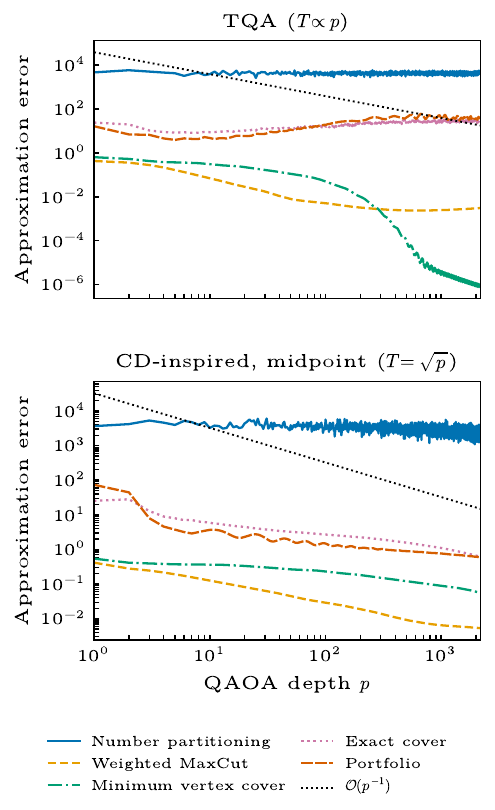}
    \caption{Approximation error versus depth for the five NP-hard problems at $n=7$ (minimization, $H_M=-\sum_i X_i$). Top: TQA with $\Delta t=0.5$ ($T\propto p$). Bottom: CD-inspired with the midpoint schedule $\lambda_k=(k-\tfrac12)/p$ and $T=\sqrt{p}$. The error is $|E_{\min}-\langle H_C\rangle|/|E_{\min}|$, except for exact cover, where $E_{\min}=0$ and the absolute error $|\langle H_C\rangle|$ is shown. The large values for number partitioning and portfolio optimization reflect their small $|E_{\min}|$ ($0.12$ and $0.167$). Each problem was run for 300\,s of wall-clock time, reaching depths between $p=2{,}129$ and $p=2{,}167$. The dotted line is a $p^{-1}$ reference anchored at $p=10$ on the number-partitioning curve. {}{}}
    \label{fig:nphard_summary}
\end{figure}

Figure~\ref{fig:nphard_summary} shows no uniform ranking. On exact cover and portfolio optimization, the CD-inspired error is the lower of the two from $p=4$ on: it decreases to $0.63$ and $0.60$ at the largest depths, while the TQA error grows to $27$ and $34$. On weighted MaxCut and minimum vertex cover, TQA is lower at almost every depth, including the largest ($3.1\times10^{-3}$ against $5.3\times10^{-3}$, and $9.9\times10^{-7}$ against $5.7\times10^{-2}$). On number partitioning, whose minimum gap is about $6\times10^{-6}$, both errors stay near $10^{3}$. None of the CD-inspired curves reaches the $p^{-1}$ regime at these depths: over $p\ge200$ they decay as $p^{-0.18}$ to $p^{-0.57}$. Three of the five instances have minimum gaps below $10^{-3}$, and with $T=\sqrt{p}\approx46$ at $p\approx2100$ the evolution is far from adiabatic, so these depths are well short of the asymptotic regime of Theorem~\ref{thm:main_scaling}(b).

\section{Discussion}\label{sec:discussion}

\subsection{Variational optimization in QAOA}

In the original formulation of QAOA \cite{farhi_quantum_2014}, a depth-$p$ circuit depends on $2p$ independent parameters, which are optimized to maximize the cost expectation. This constitutes a high-dimensional variational problem whose optimal parameters are generally instance-dependent. In their foundational work, Farhi et al. established rigorous worst-case performance guarantees for specific problem instances without requiring full optimization; for example, they proved that for the MaxCut problem on 3-regular graphs, a depth $p=1$ QAOA circuit will always achieve a cut approximation ratio $C/C_{\max}$ of at least $0.6924$ (a different quantity from the energy ratio $R(p)$ of Section~\ref{sec:scaling}) \cite{farhi_quantum_2014}.
A notable exactly solvable example is MaxCut on a cycle (the “ring of disagrees”), where it was shown that
\begin{equation}
R(p) = \frac{2p+1}{2p+2}
= 1 - \frac{1}{2p+2},
\end{equation}
implying
\begin{equation}
1 - R(p) \sim \frac{1}{p}.
\end{equation}
This scaling is obtained by explicitly optimizing over all QAOA parameters for each $p$ \cite{farhi_quantum_2014}, and relies on the special structure of the problem which allows an exact reduction to small subgraphs. As such, it does not provide a general mechanism for the emergence of $O(1/p)$ scaling in generic settings.

\subsection{Structured parameterizations and constrained optimization}

In contrast, the parameters in our construction are not independently optimized; rather, they are generated by discretizing an appropriately designed continuous-time counterdiabatic evolution. They thus lie on a low-dimensional manifold determined by the schedule. The only free quantity is the runtime constant $c$ in $T=c\sqrt{p}$, which we fix to $c=1$ rather than optimize. Because the CD-inspired schedule has a proven $O(p^{-1})$ residual-energy upper bound without any parameter optimization, it lets one trade the classical cost of optimization for circuit depth.

\subsection{Comparison with prior scaling analyses}

Kovalsky et al.~\cite{kovalsky_self_healing_2023} analyze first-order Trotterization along a complete adiabatic interpolation. They obtain an $O((\tau/T)^2) = O(p^{-2})$ digitization contribution to infidelity. Our estimate controls the total residual energy relative to the final optimum, including the error from finite-time adiabatic evolution. We obtain it by applying the adiabatic theorem to the modified path $F_\tau$ and bounding the remaining error layer by layer.

The work of Wurtz and Love \cite{wurtz_counterdiabaticity_2022} analyzes QAOA in the context of quantum annealing and critical dynamics, focusing on the transverse-field Ising model. Using Kibble--Zurek arguments, they show that for smooth schedules crossing a quantum critical point, the approximation ratio scales as
\begin{equation}
1 - R(p) \sim p^{-1/2}.
\end{equation}

They further demonstrate that modifying the annealing schedule near the critical point improves the scaling to
\begin{equation}
1 - R(p) \sim \frac{\log p}{p},
\end{equation}
reflecting the suppression of excitations through optimized passage across the critical region.

Finally, they note that fully optimized QAOA parameters can achieve
\begin{equation}
1 - R(p) \sim p^{-1},
\end{equation}
but this scaling is not derived within their framework and is instead attributed to non-smooth, fully variationally optimized protocols.

In contrast, our analysis yields
\begin{align}
\text{Naive discretisation:} \quad & 1 - R(p) = O(p^{-2/3}), \\
\text{CD-inspired QAOA:} \quad & 1 - R(p) = O(p^{-1}).
\end{align}
The $O(p^{-2/3})$ bound follows from separate adiabatic and product-formula estimates. Absorbing the leading commutator into a nearby gapped comparison Hamiltonian gives the $O(p^{-1})$ bound for the midpoint schedule.

\subsection{Origin of the convergence bound}

A key implication of our results is that an $O(1/p)$ upper bound on the approximation-ratio error can be derived from the structure of discretized adiabatic evolution, rather than requiring full variational optimization. In particular, the bound emerges from balancing competing error sources,
\begin{equation}
\epsilon_{\mathrm{adiabatic}} = O(T^{-1}),
\qquad
\epsilon_{\mathrm{disc}} = O(T^3/p^2),
\end{equation}
for comparison with the effective path $F_\tau$. Balancing these upper bounds gives $T\propto\sqrt p$.

This argument establishes a sufficient bound without full variational optimization. It also applies to midpoint-sampled annealing with the same runtime schedule, and does not establish a mechanism unique to CD parameter selection.

\subsection{Summary of conclusions for prescriptive schedules}

The results presented in this work allow us to draw several conclusions regarding the relative merits of prescriptive (zero-training) parameter schedules for QAOA.

First, the midpoint schedule admits an $O(p^{-1})$ residual-energy upper bound, compared with the baseline $O(p^{-2/3})$ bound derived here under a uniform-gap assumption. This comparison neither establishes tight exponents nor proves pointwise superiority or monotonic error decay. The increasing fixed-step TQA bound does not imply divergence of the actual error.

Second, it is expected that fully optimized (variationally trained) parameters will achieve even better performance than any prescriptive schedule, since prescriptive schedules lie on a restricted low-dimensional manifold within the full $2p$-dimensional parameter space. However, we do not have an analysis of the scaling of $\epsilon_{\mathrm{res}}(p)$ for fully optimized parameters in the general case; the $O(1/p)$ scaling observed for specific solvable instances~\cite{farhi_quantum_2014} has not been shown to extend to arbitrary problem structures.

Third, at practical circuit depths, the picture is nuanced. At a given moderate depth, optimized parameters perform best, but the classical cost of optimizing them grows quickly: in our benchmarks a fixed training budget stops improving the error beyond $p\approx70$, and per unit of CPU time the untrained CD-inspired schedule reaches lower errors (Section~\ref{sec:benchmarks}). In this regime, prescriptive schedules become the only viable option. Among the prescriptive schedules tested, none is best on every problem: fixed-step TQA is better on some instances up to the largest depths we simulated, and a TQA variant with the adaptive step of Section~\ref{sec:gap_analysis} beats the CD-inspired schedule on the two syndromes up to $p\approx10^5$. Our bounds do not establish a crossover depth or superiority over all prescriptive schedules; what distinguishes the CD-inspired schedule is its proven $O(p^{-1})$ rate. The empirical benchmarks in Section~\ref{sec:benchmarks} provide concrete illustrations of these trade-offs across diverse problem instances.

\section{Conclusion}\label{sec:conclusion}

In this work, we have established rigorous convergence scaling laws for prescribed parameter schedules in QAOA. Our analysis proceeds in three stages.

First, we derived the baseline scaling for QAOA with a naive piecewise-constant discretization of adiabatic evolution, as in the approach of Binkowski et al.~\cite{binkowski_elementary_2024}. While Binkowski et al.\ proved the first formal convergence guarantee for QAOA (showing that the cost expectation converges to the true optimum as $p \to \infty$), we derived a baseline residual-energy upper bound $\epsilon_{\mathrm{res}}(p) = O(p^{-2/3})$ under the additional assumption of a uniformly gapped path.

Second, we proved that counterdiabatic-inspired parameter schedules~\cite{wurtz_counterdiabaticity_2022} achieve an improved scaling of $\epsilon_{\mathrm{res}}(p) = O(p^{-1})$, arising from a state error of $O(p^{-1/2})$, under the fixed-profile and uniform-gap assumptions of Section~\ref{sec:scaling}. The proof incorporates the leading BCH commutator into a nearby comparison Hamiltonian and controls the midpoint remainder. The result requires a fixed smooth profile and an isolated, nondegenerate target eigenstate with a uniform gap along the full path, including its endpoints.

Third, we compared CD-inspired QAOA against fixed-step Trotterized Quantum Annealing (TQA), observing non-monotonic errors in the benchmarks. An increasing analytical upper bound does not establish divergence of the actual error, which is bounded for a fixed finite-dimensional problem. The analytical upper bound we derived for fixed-step TQA is too loose to predict where the actual error is smallest. Inverting it gives an adaptive step $\Delta t^*(p)\propto p^{-2/3}$ for which TQA converges; on the two syndromes tested, this adaptive schedule has a lower error than the CD-inspired schedule from $p\approx500$ up to $p\approx10^5$.

We observed error decay consistent with $O(p^{-1})$ on canonical models (asymmetric Ising model, MaxCut on regular graphs up to $p > 10^7$) and on demanding syndrome decoding tasks across classical codes ($[7,4,3]$ Hamming, $[7,3,4]$ dual, $[8,4,4]$ extended) and quantum stabilizer codes ($[[5,1,3]]$, $[[7,1,3]]$ Steane) in both check-based and generator-based formulations. These finite-depth observations do not prove the asymptotic bound or extend the theorem to degenerate target eigenspaces.

The prescribed midpoint schedule therefore has a convergence guarantee sharper than the baseline upper bound analyzed here, under the stated assumptions. Fully optimized parameters are expected to perform better, but the optimization cost becomes prohibitive beyond $p\approx70$ in our benchmarks, making prescriptive schedules the only practical option at high depth. Open questions include determining when empirical crossovers occur (for example, whether and where the CD-inspired schedule overtakes the adaptive TQA schedule of Section~\ref{sec:gap_analysis}, beyond the depths we simulated), the effect of the runtime constant $c$ in $T=c\sqrt{p}$, obtaining tighter comparative bounds, and extending the analysis to degenerate optima.

\bigskip

{}{}

\section*{Statement on the Use of AI Tools}

Generative AI tools (ChatGPT, Claude) were used to assist with literature exploration, clarification of technical concepts, mathematical reasoning, code development and debugging, to help draft and refine parts of the
proofs and improve the clarity of the manuscript. All AI-generated suggestions were critically reviewed and verified by the authors, who take full responsibility for the mathematical derivations, computational results, interpretations, and conclusions presented in this work.

\appendix

\section{Derivation of the Adiabatic Error Bound from Jansen--Ruskai--Seiler}
\label{app:adia}
\label{app: adia}

\begin{proof}[\textbf{Proof of Lemma \ref{lem:adiabatic}}]
We first treat the linear profile $f(s)=s$, and then give the general-profile constant. We derive the $O(1/T)$ bound on the adiabatic error directly from Theorem 3 of Jansen, Ruskai, and Seiler (JRS) \cite{jansen_bounds_2007}. 

\subsection{Statement of JRS Theorem 3 and Notation Translation}

JRS Theorem 3 provides an upper bound on the transition probability and the deviation of the time-evolved spectral projection. In the notation of JRS, the adiabatic evolution is parameterized by a time scale $\tau$, and the normalized-time propagator is $U_\tau(s)$. We define the spectral gap $g(s)$ as the energy difference between the target subspace $P(s)$ and the rest of the spectrum of the Hamiltonian $H(s)$ at time $s$. For the rank-one target projector used here ($m=1$), Theorem~3 states that for any normalized initial state $\psi\in\operatorname{ran}P(0)$,
\begin{equation}
|\langle U_\tau(s)\psi, [1-P(s)]U_\tau(s)\psi \rangle| \le A(s)^2,
\end{equation}
where $A(s)$ can be taken as the following expression (primes denote derivatives with respect to $s$):
\begin{align}
A(s) &= \frac{1}{\tau} \left[ \frac{\|P'\|}{g} \right]_{u.b.} \nonumber\\
&\quad+ \frac{1}{\tau} \int_0^s \left( \frac{\|QP'' P\| + \|P'\|^2}{g} \right. \nonumber\\
&\qquad\qquad\quad \left. + 2\frac{\|H'\|\|P'\|}{g^2} \right) ds'. \label{eq:jrs_A_s}
\end{align}
Here, the notation $f|_{u.b.}$ is shorthand for $f(0) + f(s)$, and $Q(s) = I - P(s)$ is the orthogonal complement of the projector $P(s)$.

To specialize this theorem to our case, we use the following notation:
\begin{itemize}
    \item \textbf{Time scale:} JRS uses $\tau$; we use $T$. Thus $U_\tau(s) \mapsto U_T(s)$.
    \item \textbf{Hamiltonian:} JRS uses $H(s)$; our interpolating Hamiltonian is $H(s) = (1-s)H_M + sH_C$. 
    \item \textbf{Subspace dimension:} Our target is the non-degenerate top eigenstate, so $m(s) = 1$.
    \item \textbf{Spectral gap:} JRS uses $g(s)$ as the local spectral gap. Our global minimum gap is $\Delta = \min_{s\in[0,1]} (E_{\max}(s)-E_2(s))$, ensuring $g(s) \ge \Delta > 0$.
    \item \textbf{Target quantity:} We seek to bound $\|(I-P(s))U_T(s)P(0)\|$. Because $P(0)$ is a rank-1 projector onto the top eigenstate $|\psi_0\rangle$, any state $\psi\in\operatorname{span}{|\psi_0\rangle}$ with $\|\psi\|=1$ satisfies $P(0)\psi = \psi$. Since $I-P(s)$ is a Hermitian projector, it satisfies $(I-P(s))^\dagger = I-P(s)$ and $(I-P(s))^2 = I-P(s)$. We can therefore rewrite the expectation value as $|\langle U_T(s)\psi, [I-P(s)]U_T(s)\psi \rangle| = \langle U_T(s)\psi, [I-P(s)]^\dagger [I-P(s)] U_T(s)\psi \rangle = \|[I-P(s)]U_T(s)\psi\|^2$. Therefore, JRS Theorem 3 immediately yields:
\begin{equation}
\|(I-P(s))U_T(s)P(0)\| \le A(s). \label{eq:jrs_target_bound}
\end{equation}
\end{itemize}

\subsection{Verification of Hypotheses}

We verify that our Hamiltonian $H(s) = (1-s)H_M + sH_C$ satisfies the hypotheses of JRS Theorem 3:
\begin{enumerate}
    \item \textbf{Bounded Hamiltonian:} Since $H_M$ and $H_C$ act on a finite-dimensional Hilbert space of $n$ qubits, they are bounded operators, and therefore $H(s)$ is bounded for all $s \in [0,1]$.
    \item \textbf{Regularity:} The Hamiltonian depends linearly on $s$, making it infinitely differentiable. In particular, it satisfies the $C^2$ regularity condition required by the theorem.
    \item \textbf{Spectral Gap:} By our explicit assumption, the top eigenstate is separated from the second-highest eigenstate by a strictly positive minimum gap $\Delta > 0$ for all $s \in [0,1]$.
\end{enumerate}

We now explicitly evaluate the derivatives of the Hamiltonian:
\begin{align}
H'(s) &= \frac{d}{ds} \left( (1-s)H_M + sH_C \right) = H_C - H_M, \label{eq:H_dot}\\
H''(s) &= \frac{d^2}{ds^2} \left( (1-s)H_M + sH_C \right) = 0. \label{eq:H_ddot}
\end{align}

\subsection{Bounding the Projector Derivatives}

To evaluate the bound in Eq.~\eqref{eq:jrs_A_s}, we bound the derivatives of the projector $P(s)$ using exclusively Lemma 8 of JRS. Lemma 8 provides the following inequalities (with $m=1$):
\begin{align}
\|P'\| &\le \frac{\|H'\|}{g}, \label{eq:lemma8_Pdot}\\
\|QP'' P\| &\le \frac{\|H''\|}{g} + \frac{4\|H'\|^2}{g^2}. \label{eq:lemma8_QPP}
\end{align}

Substituting our specific Hamiltonian derivatives from Eq.~\eqref{eq:H_dot} and Eq.~\eqref{eq:H_ddot} into these bounds, and exploiting $g(s) \ge \Delta$, we obtain:
\begin{align}
\|P'\| &\le \frac{\|H_C - H_M\|}{\Delta}, \label{eq:bound_Pdot}\\
\|QP'' P\| &\le 0 + \frac{4\|H_C - H_M\|^2}{\Delta^2} = \frac{4\|H_C - H_M\|^2}{\Delta^2}. \label{eq:bound_QPP}
\end{align}

\subsection{Explicit Evaluation of the Adiabatic Bound}

To bound $A(s)$ in Eq.~\eqref{eq:jrs_A_s}, we set $m=1$ and use
Eqs.~\eqref{eq:bound_Pdot} and~\eqref{eq:bound_QPP} together with
$g(s)\ge\Delta$. We first bound the two endpoint contributions.
The notation $u.b.$ tells us to evaluate $\|P'\|/g$ at $0$ and at $s$
and add the two values. This gives
\begin{align}
\left[ \frac{\|P'\|}{g} \right]_{u.b.} &= \frac{\|P'(0)\|}{g(0)} + \frac{\|P'(s)\|}{g(s)} \nonumber\\
&\le \frac{\|H_C - H_M\|}{\Delta^2} + \frac{\|H_C - H_M\|}{\Delta^2} \nonumber\\
&= \frac{2\|H_C - H_M\|}{\Delta^2}. \label{eq:bound_boundary}
\end{align}

Next, we evaluate the terms inside the integral over $s'$:
\begin{align}
\frac{\|QP'' P\|}{g} &\le \frac{1}{\Delta} \left( \frac{4\|H_C - H_M\|^2}{\Delta^2} \right) \nonumber\\
&= \frac{4\|H_C - H_M\|^2}{\Delta^3}, \label{term1_bnd} \\
\frac{\|P'\|^2}{g} &\le \frac{1}{\Delta} \left( \frac{\|H_C - H_M\|}{\Delta} \right)^2 \nonumber\\
&= \frac{\|H_C - H_M\|^2}{\Delta^3}, \label{term2_bnd} \\
\frac{2\|H'\|\|P'\|}{g^2} &\le \frac{2\|H_C - H_M\|}{\Delta^2} \left( \frac{\|H_C - H_M\|}{\Delta} \right) \nonumber\\
&= \frac{2\|H_C - H_M\|^2}{\Delta^3}. \label{term3_bnd}
\end{align}

Summing these three bounds, we see that the total integrand is bounded by
\begin{equation}
\frac{7\|H_C - H_M\|^2}{\Delta^3}.
\label{eq:bound_integrand}
\end{equation}
Thus, the integral is bounded above by
\begin{align}
\int_0^s \left( \frac{7\|H_C - H_M\|^2}{\Delta^3} \right) ds' &= s \frac{7\|H_C - H_M\|^2}{\Delta^3} \nonumber\\
&\le \frac{7\|H_C - H_M\|^2}{\Delta^3}, \label{eq:bound_integral_final}
\end{align}
since $s \in [0,1]$.

We combine the boundary evaluation in Eq.~\eqref{eq:bound_boundary} and the integrated bound in Eq.~\eqref{eq:bound_integral_final} back into Eq.~\eqref{eq:jrs_A_s} (with $\tau = T$) to obtain:
\begin{equation}
A(s) \le \frac{1}{T} \left( \frac{2\|H_C - H_M\|}{\Delta^2} + \frac{7\|H_C - H_M\|^2}{\Delta^3} \right).
\end{equation}

Finally, recalling the target bound from Eq.~\eqref{eq:jrs_target_bound}, we arrive at our desired lemma, by observing that
\begin{equation}
\|(I - P(s)) U_T(s) P(0)\| \le \frac{C_A}{T},
\end{equation}
where the explicit constant is given by
\begin{equation}
C_A(H_M, H_C, \Delta) = \frac{2\|H_C - H_M\|}{\Delta^2} + \frac{7\|H_C - H_M\|^2}{\Delta^3}.
\end{equation}

For a general profile in Assumption 3, use
$\|H'\|\le L_fD$ and $\|H''\|\le M_fD$, where $D=\|H_C-H_M\|$.
The same boundary and integral estimates give
\begin{equation}
 C_A=\frac{(2L_f+M_f)D}{\Delta^2}
       +\frac{7L_f^2D^2}{\Delta^3},
\end{equation}
as stated in Lemma~\ref{lem:adiabatic}.
\end{proof}

\begin{proof}[\textbf{Proof of Lemma \ref{lem:cd-adiabatic}}]
We specialize Theorem 3 of JRS~\cite{jansen_bounds_2007}, as in the proof of
Lemma~\ref{lem:adiabatic}.

\paragraph{Notation translation.}
\begin{itemize}
\item \textbf{Time scale:} JRS uses $\tau$ for the total time scale; we use $T$.
Our $\tau$ denotes the QAOA step size and is unrelated to the JRS $\tau$.
\item \textbf{Rescaled time and schedule:} JRS's variable is $s=t/T\in[0,1]$, and
JRS write interpolating Hamiltonians in terms of a profile $f(s)$. In this variable
$\lambda=f(s)$. Derivatives with respect to $s$ are denoted by a prime.
\item \textbf{Hamiltonian:} Write $H_{\rm eff}(s)=F_\tau(Ts)$.
The propagator satisfies $i\partial_tU_{\tau,T}=F_\tau U_{\tau,T}$.
JRS Theorem 3 applies directly to the isolated top spectral projector;
no reversal of the Schr\"odinger-equation sign is needed.
\item \textbf{Subspace dimension:} $m=1$.
\item \textbf{Spectral gap:} $g(s)$ is the gap between the top eigenvalue of
$H_{\rm eff}$ and the rest of its spectrum.
\item \textbf{Target quantity:} Let $P_\tau(s)$ be the top spectral
projector of $H_{\rm eff}(s)$. JRS Theorem 3 gives
$\epsilon_A^{\mathrm{eff}}(s):=\|(I-P_\tau(s))U_{\tau,T}(Ts)P_\tau(0)\|
\le A(s)$. At $s=1$ this is the quantity bounded in Lemma~\ref{lem:cd-adiabatic}.
\item \textbf{Dependence on $\tau$:} $H_{\rm eff}$ depends on the QAOA step size
$\tau$. JRS Theorem 3 is an explicit (non-asymptotic) inequality valid for any
fixed $C^2$ family and any time scale, so for each $T$ it applies to the family
$H_{\rm eff}$ with the corresponding value of $\tau$; all constants below are
explicit in $\tau$.
\end{itemize}

\paragraph{Verification of hypotheses.}
Write $K=[H_C,H_M]$, so $\|K\|\le2\Lambda^2$, and $D_{\rm op}=H_C-H_M$. In the variable $s$,
\begin{equation}
H_{\rm eff}(s)=H_M+f(s)\,D_{\rm op}+i\,\frac{\tau}{2}\,f(s)\bigl(1-f(s)\bigr)\,K .
\end{equation}
\begin{enumerate}
\item \textbf{Bounded Hamiltonian:} $iK$ is Hermitian, so $H_{\rm eff}$ is Hermitian.
Since $f(s)\in[0,1]$, we have $\|H(s)\|\le\Lambda$ by convexity and
$f(1-f)\le1/4$, so $\|H_{\rm eff}(s)\|\le\Lambda+\tau\Lambda^2/4$. The Hilbert space is
finite-dimensional, so $H_{\rm eff}$, $H_{\rm eff}'$ and $H_{\rm eff}''$ are bounded.
\item \textbf{Regularity:} $H_{\rm eff}$ is a polynomial in $f(s)$ and $f\in C^2$, so
$H_{\rm eff}$ is $C^2$.
\item \textbf{Spectral gap:} $H_{\rm eff}-H=+i\frac{\tau}{2}f(1-f)K$ is Hermitian with
norm at most $\tau\Lambda^2/4$. By Weyl's inequality (for Hermitian $A,B$ with
eigenvalues in decreasing order, $|\mu_k(A+B)-\mu_k(A)|\le\|B\|$ for all $k$), the
top and second eigenvalues of $H_{\rm eff}(s)$ each lie within $\tau\Lambda^2/4$ of
those of $H(s)$. Hence, by Assumption 2,
\begin{equation}
g(s)\ge\Delta-\tau\Lambda^2/2=\Delta_\tau\ge\Delta/2>0,
\end{equation}
\end{enumerate}

We now evaluate the derivatives of the Hamiltonian:
\begin{align}
H_{\rm eff}'(s)&=f'\Bigl(D_{\rm op}+i\,\frac{\tau}{2}(1-2f)\,K\Bigr),\\
H_{\rm eff}''(s)&=f''\Bigl(D_{\rm op}+i\,\frac{\tau}{2}(1-2f)\,K\Bigr)-i\,\tau\,f'^2\,K .
\end{align}
Using $|1-2f|\le1$ (since $f\in[0,1]$), $|f'|\le L_f$ and $|f''|\le M_f$,
\begin{align}
\|H_{\rm eff}'\|&\le L_f\bigl(\|D_{\rm op}\|+\tau\Lambda^2\bigr)=L_f\Gamma_\tau,
\label{eq:cd_Hdot}\\
\|H_{\rm eff}''\|&\le M_f\Gamma_\tau+2\tau\Lambda^2L_f^2 .
\label{eq:cd_Hddot}
\end{align}
Even for a linear profile ($M_f=0$), the second derivative does not vanish:
the commutator term contributes at most $2\tau\Lambda^2L_f^2=O(\tau)$ to the derivative bound.

\paragraph{Explicit evaluation of the adiabatic bound.}
For $m=1$, the second inequality of JRS Theorem~3 reads
\begin{equation}
\begin{aligned}
A(s)&\le\frac1T\left[\frac{\|H_{\rm eff}'\|}{g^2}\right]_{u.b.}\\
&\quad+\frac1T\int_0^s\left(\frac{\|H_{\rm eff}''\|}{g^2}
+\frac{7\|H_{\rm eff}'\|^2}{g^3}\right)ds'.
\end{aligned}
\end{equation}
Substituting Eqs.~\eqref{eq:cd_Hdot}--\eqref{eq:cd_Hddot} and $g\ge\Delta_\tau$,
the boundary term is bounded by
\begin{equation}
\left[\frac{\|H_{\rm eff}'\|}{g^2}\right]_{u.b.}\le\frac{2L_f\Gamma_\tau}{\Delta_\tau^2},
\end{equation}
and the integrand by
\begin{equation}
\frac{M_f\Gamma_\tau+2\tau\Lambda^2L_f^2}{\Delta_\tau^2}
+\frac{7L_f^2\Gamma_\tau^2}{\Delta_\tau^3},
\end{equation}
so that, since $s\le1$,

\begin{flalign}
&\epsilon_A^{\mathrm{eff}} \le A(s) \notag\\
&\le \frac{1}{T}\left(
  \frac{(2L_f+M_f)\Gamma_\tau+2\tau\Lambda^2 L_f^2}{\Delta_\tau^2}
  +\frac{7L_f^2\Gamma_\tau^2}{\Delta_\tau^3}\right) \notag\\
&=\frac{C_{A,\mathrm{CD}}(\tau)}{T}. &&
\end{flalign}

Here $\Gamma_\tau=D+\tau\Lambda^2$, with $D=\|H_C-H_M\|$.
Fixing $\tau_0$ with $\tau_0\Lambda^2\le\Delta$ therefore supplies a common upper bound on $C_{A,\mathrm{CD}}(\tau)$ for
$0\le\tau\le\tau_0$, as required in Lemma~\ref{lem:cd-adiabatic}. Since the correction vanishes at both endpoints,
the final projector is $P_0$ and the initial projector contains
$|\psi_0\rangle$, as required in the main-text bound.
\end{proof}

\section{Bound on the Local Remainder}
\label{app: rem}

We give an explicit version of the cubic local bound used in
Theorem~\ref{thm:main_scaling}(b). Let
$0<\tau\le\tau_0$, $\tau_0\Lambda\le\xi$, and
$\tau_0\Lambda^2\le\Delta$, with fixed $\xi\in(0,\log2)$. Set
\begin{equation}
 B_0=\Lambda+\tau_0\Lambda^2/4,\qquad
 \Gamma_0=D+\tau_0\Lambda^2,
\end{equation}
where $D=\|H_C-H_M\|$.

\subsection{Frozen-layer remainder}
For $x=\lambda(t_j)$, let $q=x(1-x)$,
$X=-i\tau H(t_j)$, and
$Y=\tau^2q[H_C,H_M]/2$. Thus
$X+Y=-i\tau F_\tau(t_j)$,
$\|X\|\le\tau\Lambda$, and $\|Y\|\le\tau^2\Lambda^2/4$.
Write $V_j=e^Ae^B$, where $A=-i\beta_jH_M$ and $B=-i\gamma_jH_C$.
Expanding both exponentials and keeping the terms $A^mB^n$ with
$m+n\le 2$ gives $I+A+B+A^2/2+AB+B^2/2$.
Since $X=A+B$ and $Y=(AB-BA)/2$, we can write this expansion as
\begin{equation}\label{rem}
 V_j=I+X+Y+X^2/2+R_V,\qquad
 \|R_V\|\le e^\xi\Lambda^3\tau^3/6.
\end{equation}
To see why this bound holds, set $a=\beta_j\Lambda$ and
$b=\gamma_j\Lambda$. Each omitted term $A^mB^n/(m!\,n!)$ has norm
at most $a^mb^n/(m!\,n!)$. Summing these bounds for $m+n\ge 3$
gives the terms of order three and higher in the expansion of
$e^{a+b}$. Since $a+b=\tau\Lambda\le\xi$, their sum is at most
$e^{\tau\Lambda}(\tau\Lambda)^3/6\le e^\xi\Lambda^3\tau^3/6$.

We now hold $F_\tau$ fixed at its midpoint value $F_\tau(t_j)$.
The evolution over one step is then $e^{-i\tau F_\tau(t_j)}=e^{X+Y}$.
Its difference from the same quadratic approximation satisfies
\begin{align}
 &\|e^{X+Y}-(I+X+Y+X^2/2)\|\nonumber\\
 &\quad\le\|X\|\|Y\|+\tfrac12\|Y\|^2
       +\tfrac16 e^{\tau B_0}(\tau B_0)^3.
\end{align}
Consequently,
\begin{equation}
 \|V_j-e^{-i\tau F_\tau(t_j)}\|
 \le B_{\mathrm{split}}\tau^3,
\end{equation}
where one possible constant is
\begin{equation}
 B_{\mathrm{split}}=
 \frac{e^\xi\Lambda^3}{6}+\frac{\Lambda^3}{4}
 +\frac{\tau_0\Lambda^4}{32}
 +\frac{e^{\tau_0B_0}B_0^3}{6}.
\end{equation}
This estimate uses exponential Taylor remainders directly. Truncating
the series for $\log(I+\Theta)$ by powers of $\Theta$ would not isolate
terms of a specified BCH or Magnus order, because $\Theta$ itself
contains every positive order in $\tau$.

\subsection{Time-variation remainder and total bound}
Define
\begin{equation}
 G_1=L_f\Gamma_0,\qquad
 G_2=M_f\Gamma_0+2\tau_0\Lambda^2L_f^2.
\end{equation}
Then $\|\dot F_\tau\|\le G_1/T$ and
$\|\ddot F_\tau\|\le G_2/T^2$. The midpoint Duhamel estimate
in Eq.~\eqref{eq:scaling_midpoint} includes both the ordinary path
and the time-varying commutator coefficient. For $T\ge1$ it gives
\begin{equation}
 \|W_j^{\mathrm{eff}}-e^{-i\tau F_\tau(t_j)}\|
 \le\left(\frac{G_2}{24}+\frac{B_0G_1}{6}\right)\tau^3.
\end{equation}
Hence the constant in the main-text local estimate may be chosen as
\begin{equation}
 B_{\mathrm{CD}}=B_{\mathrm{split}}+G_2/24+B_0G_1/6,
\end{equation}
so that
\begin{equation}
 \boxed{\|V_j-W_j^{\mathrm{eff}}\|\le B_{\mathrm{CD}}\tau^3.}
\end{equation}
All constants are independent of $T$ and $p$ on the stated range.

\section{Instantaneous Energy Spectra and Spectral Gaps}
\label{app:spectra}

To examine whether the interpolating Hamiltonian $H(\lambda) = (1-\lambda)H_M + \lambda H_C$ keeps an open gap along the path $\lambda \in [0, 1]$, as Theorem~\ref{thm:main_scaling} assumes, we compute its instantaneous spectrum for every system studied in the main text, each in the convention used there. For the maximized problems (MaxCut and all decoding problems, $H_M = \sum_i X_i$), the relevant levels are the two largest eigenvalues and the relevant gap is $\Delta(\lambda) = E_{\max}(\lambda) - E_2(\lambda)$. For MaxCut the maximum of $H_C$ is at least twofold degenerate (a cut and its complement), and the spectrum relevant to the circuit is that of the symmetric sector. Let $G$ be the group generated by the global flip $F=\prod_i X_i$ and the qubit permutations $P_\pi$ given by the automorphisms $\pi$ of the graph. Since $X_iX_iX_i=X_i$ and $X_iZ_iX_i=-Z_i$, conjugation by $F$ leaves each $X_i$ and each $Z_iZ_j=(-Z_i)(-Z_j)$ unchanged, so $FH_MF^\dagger=H_M$ and $FH_CF^\dagger=H_C$. Conjugation by $P_\pi$ maps $X_i\mapsto X_{\pi(i)}$ and $Z_iZ_j\mapsto Z_{\pi(i)}Z_{\pi(j)}$; this permutes the terms of $H_M$, and, because $\pi$ maps edges to edges, also the terms of $H_C$. Hence every $g\in G$ commutes with $H_M$ and $H_C$, and therefore with $e^{-i\beta H_M}$ and $e^{-i\gamma H_C}$ for all angles (each is a power series in the corresponding Hamiltonian). Moreover $g|+\rangle^{\otimes n}=|+\rangle^{\otimes n}$, since flipping or permuting bits only reorders the uniform superposition. Let $\mathcal H_G=\{|\psi\rangle: g|\psi\rangle=|\psi\rangle\ \forall g\in G\}$. If $|\psi\rangle\in\mathcal H_G$ and $V$ is a QAOA layer, then $gV|\psi\rangle=Vg|\psi\rangle=V|\psi\rangle$, so $V|\psi\rangle\in\mathcal H_G$; by induction on the layers, the circuit state lies in $\mathcal H_G$ at every depth and for any angles. Equivalently, $H(\lambda)$ has no matrix elements between $\mathcal H_G$ and its orthogonal complement: for the flip, if $F|s\rangle=|s\rangle$ and $F|a\rangle=-|a\rangle$, then $\langle a|H|s\rangle=\langle a|HF|s\rangle=\langle a|FH|s\rangle=-\langle a|H|s\rangle=0$. The normalized orbit sums $|\mathcal O\rangle=|\mathcal O|^{-1/2}\sum_{x\in\mathcal O}|x\rangle$ form an orthonormal basis of $\mathcal H_G$. Since $F\in G$, every maximum-cut bit string $z$ and its complement $\bar z$ belong to the same orbit, and $(|z\rangle-|\bar z\rangle)/\sqrt2$ is orthogonal to $\mathcal H_G$. The multiplicity of the largest eigenvalue of $H_C$ restricted to $\mathcal H_G$ equals the number of $G$-orbits of maximum-cut bit strings. We therefore compute the spectrum of $H(\lambda)$ restricted to $\mathcal H_G$, where the maximum is unique for both graphs shown. The asymmetric two-qubit Ising model is minimized (Section~\ref{sec:canonical}, $H_M = -(X_0+X_1)$); for it the relevant gap is $\Delta(\lambda) = E_1(\lambda) - E_0(\lambda)$ at the bottom of the spectrum.

In each figure the top panel shows the two relevant levels ($E_{\max}$ solid red and $E_2$ dashed blue for maximized problems; $E_0$ and $E_1$ for the Ising model) together with the next few levels (grey), and the bottom panel shows the gap $\Delta(\lambda)$, with its minimum $\Delta_{\min}$ marked by the dotted red line. The decoding Hamiltonians use the weights $\eta = 4$, $\alpha = 1$ of Section~\ref{sec:decoding}. For every code we show the syndrome that is hardest in the sense of Theorem~\ref{thm:main_scaling} among those it applies to: the syndrome whose cost Hamiltonian has a unique maximizer and the smallest minimum gap. Syndromes whose maximum is degenerate (several minimum-weight errors) have $E_{\max} - E_2 = 0$ at $\lambda = 1$, so the rank-one gap hypothesis fails at the endpoint; they are not shown. The decoding spectra are computed in the full Hilbert space, so for them the plotted gap is a lower bound on the gap inside the symmetric sector in which the evolution stays. The gaps are sampled on $201$--$2001$ values of $\lambda$ and the minima refined by a bounded scalar minimization; they are numerical values, not certified bounds. For all systems shown, the gap stays open on $[0,1]$, with $\Delta_{\min}$ between $0.26$ and $1.84$.

\subsection{Canonical Models: Asymmetric Ising and MaxCut}

\begin{figure}[t]
\centering
\includegraphics[width=0.75\linewidth]{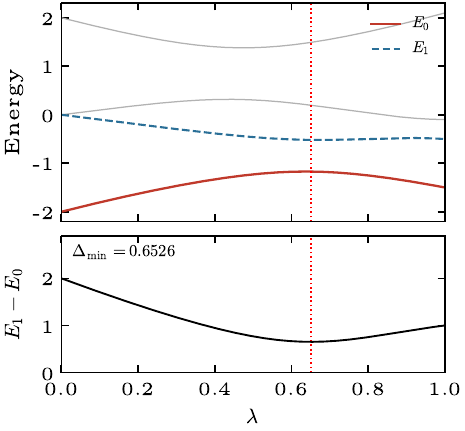}\\[4pt]
\includegraphics[width=0.75\linewidth]{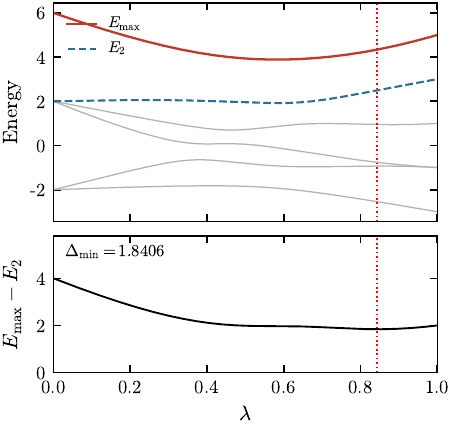}\\[4pt]
\includegraphics[width=0.75\linewidth]{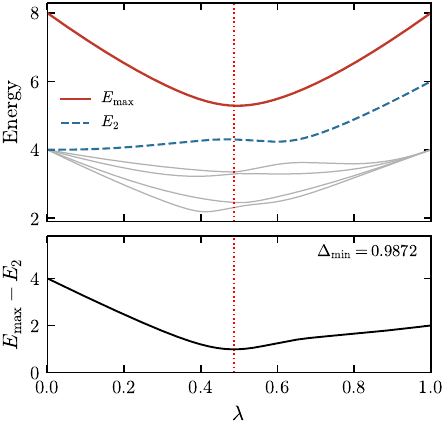}
\caption{\small Instantaneous spectra of $H(\lambda)=(1-\lambda)H_M+\lambda H_C$. Top: asymmetric two-qubit Ising model (Section~\ref{sec:canonical}). Middle and bottom: MaxCut on 3-regular graphs with $n=6$ and $n=8$ (the $g=0$ graphs of Fig.~\ref{fig:maxcut}).}
\label{fig:spec_canonical_app}
\end{figure}

Figure~\ref{fig:spec_canonical_app} displays the energy spectrum and spectral gap for the asymmetric 2-qubit Ising model ($n=2$) and combinatorial optimization on 3-regular graphs (MaxCut for $n=6$ and $n=8$).

\subsection{Classical Syndrome Decoding: Hamming, Dual, and Extended Codes}

\begin{figure}[htbp]
\centering
\includegraphics[width=0.75\linewidth]{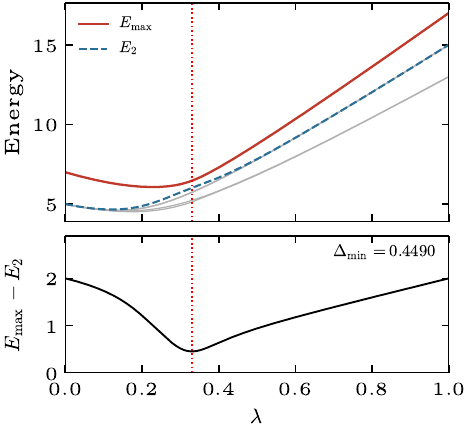}\\[4pt]
\includegraphics[width=0.75\linewidth]{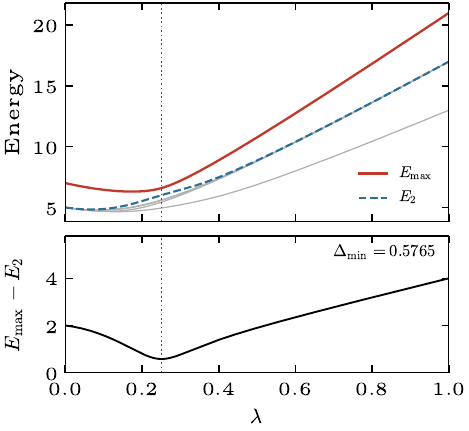}\\[4pt]
\includegraphics[width=0.75\linewidth]{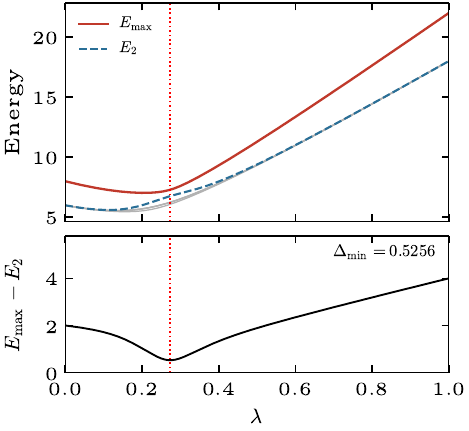}
\caption{Top of the instantaneous spectrum for syndrome decoding of the classical codes ($\eta = 4$, $\alpha = 1$, maximization): $E_{\max}$ (red), $E_2$ (dashed blue), further levels (grey), and the gap $E_{\max} - E_2$. From top to bottom: $[7,4,3]$ Hamming code, syndrome $111$ ($\Delta_{\min} = 0.449$ at $\lambda = 0.330$); $[7,3,4]$ dual code, syndrome $1101$ ($0.577$ at $0.251$); $[8,4,4]$ extended Hamming code, syndrome $0111$ ($0.526$ at $0.274$). Each is the syndrome with the smallest minimum gap among those with a unique maximizer; the minimum gaps of all syndromes are listed in the code repository.}
\label{fig:spec_classical_codes_app}
\end{figure}

Figure~\ref{fig:spec_classical_codes_app} presents the energy spectra during annealing for syndrome decoding of the classical $[7,4,3]$ Hamming code, the $[7,3,4]$ Hamming dual code, and the $[8,4,4]$ extended Hamming code.

\subsection{Quantum Code Syndrome Decoding: Check-Based vs. Generator-Based}

\begin{figure}[htbp]
\centering
\includegraphics[width=\linewidth]{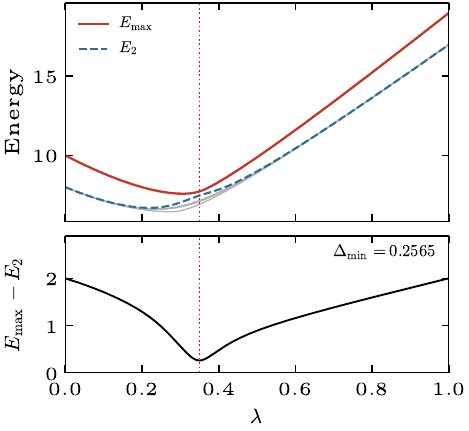}\\[4pt]
\includegraphics[width=\linewidth]{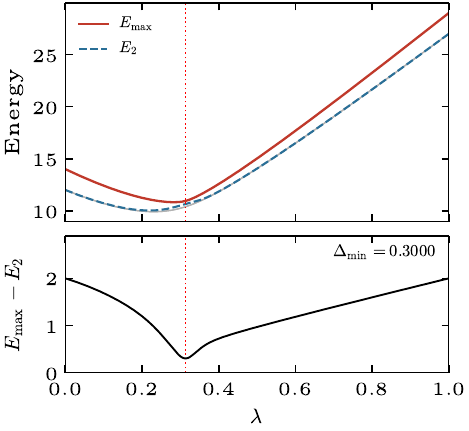}
\caption{Top of the instantaneous spectrum for check-based decoding ($\eta = 4$, $\alpha = 1$, $2n$ qubits): $E_{\max}$ (red), $E_2$ (dashed blue), further levels (grey), and the gap $E_{\max} - E_2$. Top: $[[5,1,3]]$ code, syndrome $1111$ ($10$ qubits; $\Delta_{\min} = 0.257$ at $\lambda = 0.350$). Bottom: Steane code, syndrome $111111$ ($14$ qubits, computed with the Lanczos method; $\Delta_{\min} = 0.300$ at $\lambda = 0.314$). These are the syndromes with the smallest minimum gaps among those with a unique maximizer, and the slowest to converge in Fig.~\ref{fig:quantum_check}.}
\label{fig:spec_quantum_check_app}
\end{figure}

\begin{figure}[htbp]
\centering
\includegraphics[width=\linewidth]{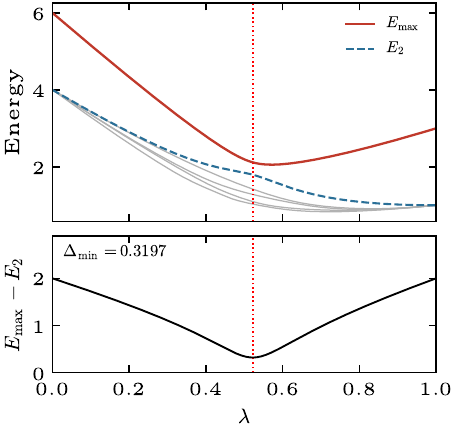}\\[4pt]
\includegraphics[width=\linewidth]{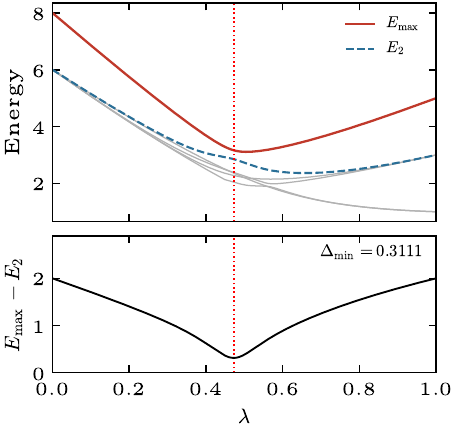}
\caption{Top of the instantaneous spectrum for generator-based decoding ($n + 1$ decoder qubits): $E_{\max}$ (red), $E_2$ (dashed blue), further levels (grey), and the gap $E_{\max} - E_2$. Top: $[[5,1,3]]$ code, syndrome $0111$ ($6$ qubits; $\Delta_{\min} = 0.320$ at $\lambda = 0.522$). Bottom: Steane code, syndrome $001001$ ($8$ qubits; $\Delta_{\min} = 0.311$ at $\lambda = 0.473$). Each is the syndrome with the smallest minimum gap among those with a unique maximizer.}
\label{fig:spec_quantum_generator_app}
\end{figure}

Figures~\ref{fig:spec_quantum_check_app} and~\ref{fig:spec_quantum_generator_app} compare the instantaneous energy spectra and non-crossing behavior for check-based ($2n$ QAOA qubits) and generator-based ($n+k$ QAOA qubits) formulations of CD-QAOA on the $[[5,1,3]]$ five-qubit code and $[[7,1,3]]$ Steane code.

\section{Gauge Freedom of the AGP Diagonal Elements}
\label{app:agp_gauge_freedom}

In this appendix, $H(\lambda)=(1-\lambda)H_M+\lambda H_C$ denotes the Hamiltonian as a function of the interpolation parameter. We assume a smooth, nondegenerate instantaneous eigenbasis for the eigenvector derivation below. The adiabatic gauge potential $A_\lambda$ is defined as the time-dependent operator that, when added to the Hamiltonian as a counterdiabatic correction $H_{\mathrm{CD}} = H(\lambda) + \dot{\lambda}A_\lambda$, ensures perfect adiabatic following. Concretely, the Schr\"odinger equation for the time-evolved state $|\psi(t)\rangle$ under $H_{\mathrm{CD}}$ must keep an initially occupied eigenstate within its instantaneous eigenspace of $H(\lambda)$. We now show why this requirement determines only the off-diagonal elements of $A_\lambda$ and leaves the diagonal ones entirely free.

\subsection*{Derivation}

Let $\{|n(\lambda)\rangle\}$ be the instantaneous eigenstates of $H(\lambda)$ with eigenvalues $\{E_n(\lambda)\}$. We expand the time-evolved state as
\begin{equation}\label{timestate}
|\psi(t)\rangle = \sum_n c_n(t)\, e^{-i\phi_n(t)} |n(\lambda(t))\rangle,
\end{equation}
where $\phi_n(t) = \int_0^t E_n(\lambda(t'))\,dt'$ is the dynamical phase. Substituting into the Schr\"odinger equation $i\partial_t|\psi\rangle = H_{\mathrm{CD}}|\psi\rangle$ and projecting onto $\langle m(\lambda)|$, one obtains
\begin{align}
\dot{c}_m &= -\sum_n c_n\, e^{i(\phi_m - \phi_n)} \langle m | \partial_t | n \rangle \nonumber\\
&\quad - i\dot{\lambda}\sum_n c_n\, e^{i(\phi_m - \phi_n)} \langle m | A_\lambda | n \rangle. \label{eq:cdot_m}
\end{align}
The time derivative of an eigenstate satisfies $\partial_t|n\rangle = \dot{\lambda}\partial_\lambda|n\rangle$, so $\langle m|\partial_t|n\rangle = \dot{\lambda}\langle m|\partial_\lambda|n\rangle$. For $m \neq n$, differentiating $H|n\rangle = E_n|n\rangle$ with respect to $\lambda$ and projecting onto $\langle m|$ gives
\begin{equation}
\langle m|\partial_\lambda|n\rangle = \frac{\langle m|\partial_\lambda H|n\rangle}{E_n - E_m}, \quad m \neq n.
\end{equation}

Perfect adiabatic following means that if the system is initially
prepared in the instantaneous eigenspace corresponding to $|n(\lambda)\rangle$,
it remains in that eigenspace throughout the evolution. In terms of the
expansion in Eq. \eqref{timestate}, this requires
$c_m(t)=0$ for every $m\neq n$ and for all time $t$ when initially $c_m(0)=0$.
Consequently,
perfect adiabatic following requires $\dot{c}_m = 0$ whenever $c_m = 0$ for $m \neq n$. 

\begin{equation} \label{cdotsimp}
\dot{c}_m= - c_n e^{i(\phi_m-\phi_n)}[\langle m \vert \dot{n}\rangle +i\dot{\lambda}\langle m\vert A_{\lambda}\vert n\rangle]
\end{equation}

Noting that both $c_n$ and the exponential are nonzero, and that $\ket{\dot n}=\dot{\lambda}\partial_{\lambda}\ket{n}$, requiring $\dot{c}_m=0$ for $m\ne n$ at arbitrary driving rates gives {} {}
\begin{align}
\langle m | A_\lambda | n \rangle = i\langle m | \partial_\lambda | n \rangle = i\frac{\langle m|\partial_\lambda H|n\rangle}{E_n - E_m}
\end{align}
which is Eq. \eqref{adiel} of the main text.

\subsection*{Why the Diagonal is Free}

The condition for perfect adiabatic following constrains only the
$m\neq n$ projections of $\dot{c}_m$, since these terms describe
transitions between different instantaneous eigenspaces. For the
diagonal term $m=n$, Eq. \eqref{cdotsimp} gives
\[
\dot{c}_n
=
-\langle n|\dot{n}\rangle c_n
-i\dot{\lambda}\langle n|A_\lambda|n\rangle c_n.
\]
For a state that remains entirely in the eigenspace $|n\rangle$,
i.e., $c_{m\neq n}=0$, the first term describes the phase associated
with the changing instantaneous eigenstate, while the second term
describes the additional phase generated by the diagonal element of
the gauge potential.

We now choose the conventional gauge
\[
\langle n|A_\lambda|n\rangle=0.
\]
Thus,
under this gauge choice,
\[
\dot{c}_n
=
-\langle n|\dot{n}\rangle c_n.
\]
Consequently, $c_n$ acquires the geometric phase associated with the
path of the instantaneous eigenstate. Since
$\langle n|\dot{n}\rangle$ is purely imaginary for normalized
eigenstates, this term changes only the phase of $c_n$ and leaves
$|c_n|^2$ unchanged.

The diagonal element $\langle n|A_\lambda|n\rangle$, which must be real because $A_\lambda$ is Hermitian, therefore
represents an additional phase freedom that is not constrained by
transitionless evolution. Setting it to zero fixes this freedom
without affecting the probability of remaining in the instantaneous
eigenspace. The geometric phase arising from
$\langle n|\dot{n}\rangle$, however, remains and is physically
associated with the geometry of the instantaneous eigenstate
manifold.

\subsection*{Standard Gauge Choice}

Under the conventional choice $\langle n|A_\lambda|n\rangle = 0$ for all $n$, the AGP generates no additional diagonal phase: the state still acquires the dynamical phase and the geometric (Berry) phase associated with $\langle n|\dot n\rangle$. This gauge is the one adopted throughout the main text and is standard in the counterdiabatic driving literature~\cite{claeys_floquet-engineering_2019}.

\section{Time-Ordered Evolution, the Dyson Series, and the Magnus Expansion}
\label{app:dyson_magnus}

The evolution of a quantum system governed by a time-dependent Hamiltonian $H(t)$ is described by the unitary propagator $U(t, t_0)$, which satisfies the Schr\"odinger equation
\begin{equation}
i \frac{\partial}{\partial t} U(t, t_0) = H(t) U(t, t_0), \quad \text{with} \quad U(t_0, t_0) = I.
\end{equation}
Integrating this equation yields an integral equation for $U(t, t_0)$:
\begin{equation}
U(t, t_0) = I - i \int_{t_0}^t H(t') U(t', t_0) \, dt'.
\end{equation}
Solving this recursively by repeated substitution leads to an infinite series:
\begin{align}
U(t, t_0) &= I - i \int_{t_0}^t H(t_1) \, dt_1 \nonumber\\
&\quad + (-i)^2 \int_{t_0}^t dt_1 \int_{t_0}^{t_1} dt_2 \, H(t_1) H(t_2) + \dots
\end{align}
Since $H(t)$ generally does not commute with itself at different times (i.e., $[H(t_1), H(t_2)] \neq 0$), the ordering of the Hamiltonian operators in the integrand is strictly important. The operators must be arranged such that those acting at later times appear to the left of those acting at earlier times.

To express this compactly, one introduces the time-ordering operator $\mathcal{T}$, which orders products of time-dependent operators chronologically (earliest times to the right). With this operator, the domain of integration for each nested integral can be extended to the full interval $[t_0, t]$ by introducing a factor of $1/n!$ to compensate for the overcounting of time-ordered permutations:
\begin{align}
U(t, t_0) &= \sum_{n=0}^\infty \frac{(-i)^n}{n!} \int_{t_0}^t dt_1 \dots \int_{t_0}^t dt_n \nonumber\\
&\quad \times \mathcal{T} \{ H(t_1) \dots H(t_n) \}.
\end{align}
This series is formally re-summed as the time-ordered exponential, known as the Dyson series:
\begin{equation}
U(t, t_0) = \mathcal{T} \exp\left( -i \int_{t_0}^t H(t') \, dt' \right).
\end{equation}
In Section~\ref{sec:scaling}, $U(b_j,a_j)$ is the exact interval propagator under $H(t)$, while $W_j^{\mathrm{eff}}$ is the interval propagator under $F_\tau(t)$.

While the Dyson series provides a formal solution as an infinite sum of integrals, it is often more convenient to express the unitary evolution operator as a single exponential:
\begin{equation}
U(t, t_0) = \exp(\Omega(t, t_0)),
\end{equation}
where $\Omega(t, t_0)$ is an anti-Hermitian operator derived via the Magnus expansion. On intervals where it converges (a sufficient condition is $\int_{t_0}^t\|H(u)\|\,du<\pi$), the Magnus expansion represents $\Omega(t, t_0)$ as an infinite series $\Omega = \sum_{k=1}^\infty \Omega_k$, where the first few terms are given by integrals of nested commutators of the Hamiltonian evaluated at different times:
\begin{align}
\Omega_1(t, t_0) &= -i \int_{t_0}^t H(t_1) \, dt_1, \\
\Omega_2(t, t_0) &= -\frac{1}{2} \int_{t_0}^t dt_1 \int_{t_0}^{t_1} dt_2 \, [H(t_1), H(t_2)]
\end{align}
\begin{align} 
& \Omega_3(t, t_0) \nonumber \\
& = \frac{i}{6} \int_{t_0}^t dt_1 \int_{t_0}^{t_1} dt_2 \int_{t_0}^{t_2} dt_3 \, \Big( [H(t_1), [H(t_2), H(t_3)]] \nonumber\\
&\qquad \qquad \qquad + [H(t_3), [H(t_2), H(t_1)]] \Big).
\end{align}
The Magnus expansion is particularly powerful in numerical analysis and quantum control because, unlike truncations of the Dyson series, any finite truncation of the Magnus series (e.g., $U \approx \exp(\Omega_1 + \Omega_2)$) exactly preserves the unitarity of the evolution operator. The local bounds in Section~\ref{sec:scaling} are established directly using Taylor remainders and Duhamel's formula, without requiring convergence of the Magnus series.

\def\UrlBreaks{\do\/\do-\do\_}
\bibliographystyle{unsrtnat}
\bibliography{qaoa}

\end{document}